%% file: main.tex
\documentclass{article}

\usepackage[main, final]{neurips_2026}

\usepackage[utf8]{inputenc} %
\usepackage[T1]{fontenc}    %
\usepackage{hyperref}       %
\usepackage{url}            %
\usepackage{booktabs}       %
\usepackage{amsfonts}       %
\usepackage{nicefrac}       %
\usepackage{microtype}      %
\usepackage{xcolor}         %
\usepackage[normalem]{ulem} %

\usepackage{amsmath}
\usepackage{amssymb}
\usepackage{mathtools}
\usepackage{amsthm}

\usepackage[ruled,vlined,linesnumbered]{algorithm2e}
\usepackage{caption}
\usepackage{subcaption} 

\usepackage[capitalize,noabbrev]{cleveref}

\theoremstyle{plain}
\newtheorem{theorem}{Theorem}[section]
\newtheorem{proposition}[theorem]{Proposition}
\newtheorem{lemma}[theorem]{Lemma}

\theoremstyle{definition}
\newtheorem{definition}[theorem]{Definition}

\theoremstyle{remark}
\newtheorem{remark}[theorem]{Remark}

\input{defs}

\title{A Unified Semismooth Newton Approach to Multitask and Multivariate Square-Root Lasso Problems}

\author{%
    Dongwon Kim\\
    Department of Statistics\\
    Seoul National University\\
    \texttt{dongwonida@snu.ac.kr}
    \And
    Taehyoung Kim\\
    Department of Statistics\\
    University of Michigan \\
    \texttt{taehykim@umich.edu}
    \AND
    Sungdong Lee \\
    Department of Mathematical\\
    Data Science\\
    Hanyang University ERICA\\
    \texttt{sd413@hanyang.ac.kr}
    \And
    Joong-Ho Won\\
    Department of Statistics\\
    Seoul National University\\
    \texttt{won.j@snu.ac.kr}
}

\allowdisplaybreaks

\begin{document}

\maketitle

\begin{abstract}
  We study scalable second-order algorithms for high-dimensional square-root Lasso problems with multiple responses. The resulting estimators preserve the scale-free tuning property of their single-response counterpart, but accurate large-scale computation is challenging because both the loss and penalty terms are nonsmooth. In this paper, we propose a computational framework that universally applies to multitask and multivariate square-root Lasso models (which include the single-response version) based on the Douglas-Rachford splitting. We solve the nonsmooth equation induced by the splitting by a regularized semismooth Newton method with projection and fixed-point safeguards. Despite the nonsmoothness of the problem, the structure of the proximal maps and generalized Jacobian leads to a reduced Newton system in a much smaller dimension than that in the original space, promoting scalability. Our method enjoys global
  convergence and, under suitable regularity conditions, locally quadratic convergence.
  Experiments on synthetic regression problems and large-scale multi-omic data 
  demonstrate statistical accuracy comparable to that of recent model-specific solvers, together with substantial gains in computational efficiency and scalability, particularly in high-dimensional settings.
\end{abstract}

\section{Introduction}
\label{sec:intro}
\input{section/1-intro}

\section{Douglas-Rachford Splitting and Semismooth Equation}\label{sec:semismooth}
\label{sec:drs_sqrt_lasso}
\input{section/2-properties}

\section{A Regularized Semismooth Newton Method with Safeguard Steps}
\label{sec:assn}

\input{section/3-assn}

\section{Numerical Experiments}
\label{sec:experiment}
\input{section/4-experiment}

\section{Conclusion}
\label{sec:conclusion}

\input{section/5-conclusion}

\section{Limitations}
\label{sec:limitation}
The present framework focuses on convex square-root Lasso problems
with an $\ell_{2,1}$ penalty and Frobenius or nuclear norm losses.
While the proposed method enjoys global convergence, its local
quadratic convergence requires additional conditions, including
the threshold nondegeneracy condition~\eqref{ass:fast_local_nondeg}
and the regularity conditions of Theorem~\ref{thm:Gstar_nonsingular}.
Moreover, the probabilistic guarantees for the residual conditions
in Theorem~\ref{thm:Gstar_nonsingular} rely on prediction
consistency under standard high-dimensional scaling.
Although the reduced Newton system has dimension $nq$,
the nuclear norm case requires singular-value decompositions,
making large $n$ and $q$ computationally challenging.

\section{Acknowledgments}
D. Kim and J.-H. Won were supported by the AI-Bio Research Grant through Seoul National University (No. 0413-20230050), Institute of Information \& Communications Technology Planning \& Evaluation (IITP) grant funded by the Korea government (MSIT, No. RS-2021-II211343, Artificial Intelligence Graduate School Program (Seoul National University)), and by the National Research Foundation of Korea (NRF) grant funded by the Korea government (MSIT, No. RS-2024-00337691).
S. Lee was supported by Hanyang University ERICA (HY-202600000003861).

\bibliographystyle{plain}
\bibliography{references}

\newpage
\appendix
\onecolumn
\begin{center}
    \Large{Supplementary Material for ``A Unified Semismooth Newton Approach to Multitask and Multivariate Square-Root Lasso Problems''}
\end{center}
\input{appendix/proof/drs}
\input{appendix/proof/Jacobian}
\input{appendix/proof/Newt_Fro}
\input{appendix/proof/Newt_nuclear}
\input{appendix/proof/fast2}
\input{appendix/Experiment/metrics_implement}
\input{appendix/Experiment/univariate}

\section{Additional experimental results}
\label{app:additional_experiments}
\input{appendix/Experiment/additional_experiments}

\end{document}

%% file: defs.tex
\DeclareMathOperator{\prox}{\bf prox}

\DeclareMathOperator{\diag}{diag}

%% file: section/1-intro.tex
For the univariate linear model, $y=X\beta_0+\sigma\varepsilon$, where $y\in\mathbb R^n$ is the response vector, $X\in\mathbb R^{n\times p}$ is the design matrix,  $\beta_0\in\mathbb R^p$ is the unknown coefficient vector, and $\sigma>0$ is an unknown noise level, the Lasso \citep{tibshirani1996regression} estimates $\beta_0$ by solving
\begin{equation}\label{eq:intro_lasso}
  \min_{\beta\in\mathbb R^p}
  \frac{1}{n}\|y-X\beta\|_2^2+\lambda\|\beta\|_1.
\end{equation}
The $\ell_1$ penalty promotes sparse solutions and has made the Lasso one of the most widely used tools for high-dimensional regression. 
However, the statistically principled choice of the tuning parameter $\lambda$ in \eqref{eq:intro_lasso} depends on the unknown noise scale $\sigma$ \citep{bickel2009simultaneous, belloni2011square}.
In practice, this dependence typically requires variance estimation or repeated cross-validation, both of which can be unstable or computationally demanding in large-scale high-dimensional problems.
 
The square-root Lasso \citep{belloni2011square} was
introduced to reduce this dependence on the unknown noise scale.
It replaces the squared loss in \eqref{eq:intro_lasso} by the Euclidean norm of the residual:
\begin{equation}\label{eq:intro_sqrt_lasso}
  \min_{\beta\in\mathbb R^p}
  \frac1{\sqrt n}\|y-X\beta\|_2+\lambda\|\beta\|_1.
\end{equation}
The main statistical appeal of \eqref{eq:intro_sqrt_lasso} is its pivotality, in that the canonical choice of $\lambda$ does not explicitly depend on the unknown noise level $\sigma$.
This scale-free property is particularly attractive in high-dimensional settings, where accurate noise estimation may itself be a difficult problem.

Many modern datasets, however, involve multiple responses observed on the same set of predictors.
Examples include multi-task learning and multi-omics studies, where a common set of covariates may jointly affect several response variables.
Let $Y\in\mathbb R^{n\times q}$ be a response matrix %
and $B_0\in\mathbb R^{p\times q}$ be the unknown coefficient matrix.
We consider the multivariate linear model $Y = XB_0 + E$, where the rows of $E$ are independent mean-zero $q$-dimensional random vectors with common unknown covariance matrix $\Sigma_0$.

A natural analogue of sparsity in this setting is row sparsity, where only a small subset of rows of $B_0$ are nonzero and hence only a small subset of predictors is active across the responses. A standard row-sparse least-squares estimator for this structure is the multitask Lasso \citep{kim2010tree}:
\begin{equation}\label{eq:multivariate_lasso}
  \min_{B\in\mathbb R^{p\times q}}
  \frac{1}{n}\|Y-XB\|_F^2+\lambda\|B\|_{2,1},
  \qquad
  \|B\|_{2,1}:=\sum_{j=1}^p\|B_{j:}\|_2,
\end{equation}
where $\|\cdot\|_F$ is the Frobenius norm and $B_{j:}$ is the $j$-th row of $B$.
As in the univariate case, however, the tuning parameter in this formulation depends on the scale of the noise \citep{lounici2011oracle}. This motivates multivariate square-root formulations, which replace the quadratic residual loss by a matrix norm 
so as to preserve the scale-free tuning principle. 

Extension of the square-root Lasso \eqref{eq:intro_sqrt_lasso} to the multivariate setting comes in two flavors in the literature.
One is the straightforward modification of the multitask Lasso \eqref{eq:multivariate_lasso}, hence called the multitask square-root Lasso \citep{bunea2013group,massias2020support}.
The other is to replace the Frobenius norm with the nuclear norm $\|\cdot\|_*$ to incorporate response dependence through the singular-value structure of the residual, called the multivariate square-root Lasso \citep{van2016chi, molstad2022new}.
Although these two formulations are motivated by different statistical structures, both combine a square-root-type residual loss with an $\ell_{2,1}$ row-sparsity penalty.

With appropriate normalizations, these two formulations can be concisely written as
\begin{equation}\label{eq:intro_unified}
  \min_{B\in\mathbb R^{p\times q}}
  \rho(Y-XB)+\lambda\|B\|_{2,1},
  \qquad \lambda>0,
\end{equation}
where
\begin{equation}\label{eq:rho_choices}
  \rho(V)
  :=
  \begin{cases}
    \dfrac{1}{\sqrt{nq}}\|V\|_F,
    & \text{multitask square-root Lasso},\\[2mm]
    \dfrac{1}{\sqrt{nq(n\wedge q)}}\|V\|_*,
    & \text{multivariate square-root Lasso}.
  \end{cases}
\end{equation}
This formulation reduces to the univariate square-root Lasso \eqref{eq:intro_sqrt_lasso} when $q=1$.

The computational difficulty of \eqref{eq:intro_unified} comes from 
the fact that it is the sum of two nonsmooth functions.
In the nuclear %
norm case, this difficulty is further amplified by the singular-value structure and possible rank deficiency of the residual matrix \citep{molstad2022new}.
General-purpose %
conic
programming solvers can solve this problem in principle,
but they do not exploit the row-sparse and residual-specific structure of \eqref{eq:intro_unified} and do not scale well with increasing $p$, $q$, and $n$.
First-order methods, including the alternating direction method of multipliers (ADMM), are more scalable and have been developed for related multivariate square-root formulations \citep{molstad2022new}, but they may require many iterations to reach high accuracy.
Therefore, realizing the statistical benefits of square-root formulations requires algorithms that can solve the associated nonsmooth optimization problems both accurately and efficiently.
Unfortunately, quite different approaches have been employed to solve the different flavors of square-root Lasso problems \cite{massias2020support,molstad2022new,ndiaye2017efficient}.

In this paper, we address
this computational demand by proposing a regularized semismooth Newton method based on Douglas--Rachford splitting (DRS) applied to a constrained reformulation of \eqref{eq:intro_unified},
unifying the three flavors of square-root Lasso.
Instead of the conventional, first-order fixed-point iteration
applied to the resulting DRS operator, 
we regard the fixed-point problem as a nonsmooth equation and adopt the regularized semismooth Newton framework of \citep{xiao2018regularized}.

The key observation is that the DRS residual mapping is strongly semismooth and monotone.
Strong semismoothness permits a Newton-type %
iteration
based on the generalized Jacobian, while monotonicity implies positive semidefiniteness of the generalized Jacobian elements and provides a simple basis for globalization.
Since generalized Jacobian elements %
may be singular, %
the Newton equation is solved in a regularized form and is combined with projection and fixed-point safeguard steps.
The resulting method retains the stability of the operator-splitting scheme while allowing for quadratic convergence once the iterates approach a solution.

Beyond this general framework, the key computational attraction of the proposed method is that
the Newton system need not be solved in the full $(p+n)q$-dimensional variable space.
By exploiting the row-active structure induced by the $\ell_{2,1}$ penalty and the proximal structure of the residual loss, we derive reduced Newton systems whose size is governed mainly by the sample-response dimension rather than the full predictor dimension.
This reduction is particularly important in high-dimensional regimes where $p$ is much larger than $n$.
For the multitask and multivariate square-root Lasso problems, we derive sufficient conditions for the nonsingularity of generalized Jacobian elements of the DRS residual, as required for local quadratic convergence.
We further connect the local convergence analysis to high-dimensional statistical theory by showing that, under standard sparse high-dimensional assumptions, prediction consistency implies that the relevant residual conditions hold with high probability.

The numerical results support this computational motivation.
Across %
all the flavors of square-root Lasso,
we compare the proposed method with recent solvers tailored to each %
flavor.
In synthetic experiments, the proposed method solved problem \eqref{eq:intro_unified} in fewer iterations and less wall-clock time.
The gain is much larger in the real-world multi-omic data experiments featuring $p$ and $q$ as large as $100{,}000$ and $200$, respectively.

%% file: section/2-properties.tex
\subsection{Variable splitting, fixed-point residual, and basic properties}

We specify the DRS formulation associated with \eqref{eq:intro_unified} on $\mathcal H:=\mathbb R^{p\times q}\times\mathbb R^{n\times q}$, equipped with the product Frobenius inner product and the induced norm $\|\cdot\|_{\mathcal H}$.
Let us
introduce the %
residual block $V=Y-XB$ and rewrite the problem \eqref{eq:intro_unified} as
\begin{equation}\label{eq:split_problem}
  \min_{B,V}
  \lambda\|B\|_{2,1} + \rho(V)
  \quad
  \text{subject to}
  \quad
  XB + V = Y.
\end{equation}
Let $Z=(B, V)\in\mathcal{H}$ and define
$h(Z)=\lambda\|B\|_{2,1}+\rho(V)$ and $\mathcal C=\{Z\in\mathcal H:XB+V=Y\}$
to write \eqref{eq:split_problem} as
\[
  \min_{Z\in\mathcal H}
  h(Z)+\delta_{\mathcal C}(Z),
\]
where $\delta_{\mathcal C}$ %
is the $0/\infty$
indicator function of $\mathcal C$.
If we let $\Pi_{\mathcal C}=\prox_{\delta_{\mathcal C}}$, where
\[
  \prox_f(W) 
  := 
  \arg\min_{U\in\mathcal H} \left\{ f(U)+\frac12\|U-W\|_{\mathcal H}^2 \right\}
\]
is the proximal operator of $f$, then
the associated DRS fixed-point operator is
\[
  T_{\rm DRS}(Z)
  :=
  Z+\Pi_{\mathcal C}\bigl(2\prox_h(Z)-Z\bigr)-\prox_h(Z).
\]

If $Z^*$ is a fixed point of $T_{\text{DRS}}$, i.e., $Z^* = T_{\text{DRS}}(Z^*)$, then $\prox_h(Z^*)$ solves \eqref{eq:split_problem} \citep[Lemma~2.6(iii)]{combettes2004solving}. In this regard, define the fixed-point residual
\begin{equation}\label{eq:F_closed_general}
  F(Z):=Z-T_{\rm DRS}(Z)=\prox_h(Z)-\Pi_{\mathcal C}\bigl(2\prox_h(Z)-Z\bigr).
\end{equation}
Then the root of $F$ is a fixed point of $T_{\text{DRS}}$. 
It turns out that $F$ is strongly semismooth and monotone (see \S\ref{app:regularity_definitions} for the definitions), hence we can apply the regularized semismooth Newton framework of \citep{xiao2018regularized} for solving $F(Z)=0$, rather than the conventional fixed-point iteration $Z^{k+1} = T_{\text{DRS}}(Z^k)$, e.g., as realized by ADMM.

\begin{theorem}\label{thm:drs_residual_properties}
For both choices of $\rho$ in \eqref{eq:rho_choices}, the DRS residual $F$ in \eqref{eq:F_closed_general} is strongly semismooth, monotone, and firmly nonexpansive. 
Moreover, every %
Clarke generalized Jacobian $G$ of $F$ at $Z$
is positive semidefinite in the sense that $\langle H,G[H]\rangle_{\mathcal H}\ge0$ for $ H\in\mathcal H$.
\end{theorem}
The definition of (Clarke) generalized Jacobian can also be found in \S\ref{app:regularity_definitions}.

\subsection{Closed-form expression for the DRS residual}
We now give the closed forms of the proximal %
operators
that define the DRS residual in \eqref{eq:F_closed_general}. 
Since $h(Z)=\lambda\|B\|_{2,1}+\rho(V)$ is separable in %
$B$ and $V$, the $\prox_h(Z)$
decomposes as
\[
  \prox_h(Z)
  =
  \bigl(\prox_{\lambda\|\cdot\|_{2,1}}(B),\prox_\rho(V)\bigr).
\]
The coefficient proximal mapping is rowwise block soft-thresholding,
\begin{equation}\label{eq:prox_l21_main}
  \bigl(\prox_{\lambda\|\cdot\|_{2,1}}(B)\bigr)_{j:}
  =
  \left(1-\frac{\lambda}{\|B_{j:}\|_2}\right)_+ B_{j:},
  \qquad j=1,\ldots,p.
\end{equation}

For the residual block, the %
multitask square-root Lasso case yields
\begin{equation}\label{eq:prox_frob_main}
  \prox_\rho(V)
  =
  \left(1-\frac{\kappa_F}{\|V\|_F}\right)_+V,
  \quad
  \kappa_F:=1/\sqrt{nq}
  .
\end{equation}
For the %
multivariate square-root Lasso case,
let $U\diag(\sigma_i)W^\top$ be a singular value decomposition of $V$.
Then
\begin{equation}\label{eq:prox_nuclear_main}
  \prox_\rho(V)
  =
  U\diag\bigl((\sigma_i-\kappa_N)_+\bigr)W^\top,
  \quad
  \kappa_N:=1/\sqrt{nq(n\wedge q)}
  ,
\end{equation}
which corresponds to soft-thresholding of singular values.

The mapping $\Pi_{\mathcal{C}}$ is the projection onto the affine set $\mathcal{C}$. Specifically, letting $M:=(XX^\top+I_n)^{-1}$, we have
\[
  \Pi_{\mathcal C}(Z)=\mathcal{P}(Z) + c_{\mathcal C},
  \qquad
  c_{\mathcal C}:=(X^\top MY,MY),
\]
where the linear part is
\begin{equation}\label{eq:P_operator_main}
  \mathcal{P}(Z) = \mathcal P(B,V)
  =
  \left(
    B-X^\top M(XB+V),
    V-M(XB+V)
  \right).
\end{equation}
The derivation is given in Appendix~\ref{app:closed_forms_general}.

Finally,
substituting this affine form into \eqref{eq:F_closed_general} yields
\begin{equation}\label{eq:F_affine_p_main}
  F(Z)
  =
  (I_{\mathcal H}-2\mathcal P)\prox_h(Z)+\mathcal PZ-c_{\mathcal C}.
\end{equation}
Hence all nonsmoothness of $F$ is inherited from the proximal map $\prox_h$, while the remaining operations are affine. 
The only component that depends on the choice of $\rho$ is the proximal mapping for the residual block, $\prox_\rho$.
This representation is the starting point for the generalized Jacobian and the
reduced Newton system derived in Section~\ref{sec:assn}.

%% file: section/3-assn.tex
\subsection{Generalized Jacobian and regularized Newton equation}

At iteration $k$, the regularized semismooth Newton direction $\Delta Z^k$ is  defined by
\begin{equation}\label{eq:regularized_newton_main}
  \bigl(G^k+\mu_k I_{\mathcal H}\bigr)\Delta Z^k
  =
  -F(Z^k),
  \qquad
  \mu_k:=\theta_k\|F(Z^k)\|_{\mathcal H},
  \qquad
  \theta_k>0,
\end{equation}
where $G^k$ is a generalized Jacobian of $F$ at $Z^k$. %
From the affine representation \eqref{eq:F_affine_p_main}, it follows that 
\begin{equation}\label{eq:Gk_selection_main}
  G^k
  :=
  (I_{\mathcal H}-2\mathcal P)J^k+\mathcal P
  \in \partial F(Z^k)
\end{equation}
is the desired generalized Jacobian. Here, $J^k$ is a linear operator such that
\begin{equation}\label{eq:Jk_selection_main}
  J^k[H]
  :=
  \bigl(D_B^k[H_B],D_V^k[H_V]\bigr)
\end{equation}
for a direction $H=(H_B,H_V)\in\mathcal H$;
$D_B^k$ and $D_V^k$ are generalized Jacobians of $\prox_{\lambda\|\cdot\|_{2,1}}$ and $\prox_\rho$ at $B^k$ and $V^k$, respectively.

We now give a concrete selection of $D_B^k$ and $D_V^k$.
For the coefficient block, write $b_j^k:=(B^k_{j:})^\top$. 
Define the rowwise operator $D_B^k$ by
\begin{equation}\label{eq:DB_main}
  \bigl(D_B^k[H_B]\bigr)_{j:}
  =
  \bigl(D_j^k[(H_B)_{j:}^\top]\bigr)^\top,
  \qquad j=1,\ldots,p,
\end{equation}
where
\begin{equation}\label{eq:Dj_main}
  D_j^k
  =
  \begin{cases}
  \displaystyle
  \left(1-\frac{\lambda}{\|b_j^k\|_2}\right)I_q
  +\frac{\lambda}{\|b_j^k\|_2^3}b_j^k(b_j^k)^\top,
  & \|b_j^k\|_2>\lambda,\\[2ex]
  0_{q\times q},
  & \|b_j^k\|_2\le \lambda .
  \end{cases}
\end{equation}

For the %
multitask square-root Lasso case,
we choose
\begin{equation}\label{eq:DV_fro_main}
  D_V^k[H_V]
  =
  \begin{cases}
  \displaystyle
  \left(1-\frac{\kappa_F}{\|V^k\|_F}\right)H_V
  +
  \frac{\kappa_F\langle V^k,H_V\rangle_F}{\|V^k\|_F^3}V^k,
  & \|V^k\|_F>\kappa_F,\\[2ex]
  0_{n\times q},
  & \|V^k\|_F\le \kappa_F.
  \end{cases}
\end{equation}

For the %
multivariate square-root Lasso case,
we use a generalized Jacobian of the singular-value soft-thresholding map. 
Consider first the case $n\le q$, and let
\[
  V^k
  =
  U^k
  \begin{bmatrix}
    \diag(\sigma_i^k) & 0
  \end{bmatrix}
  (W^k)^\top,
  \qquad
  W^k=[W_1^k\; W_2^k],
\]
be a singular value decomposition of $V^k$.
Set $s_i^k=(\sigma_i^k-\kappa_N)_+$. For a direction $H_V\in\mathbb R^{n\times q}$, define
\[
  \widehat H_1:=(U^k)^\top H_V W_1^k,
  \qquad
  \widehat H_2:=(U^k)^\top H_V W_2^k,
\]
and write $S(A)=(A+A^\top)/2$ and $T(A)=(A-A^\top)/2$.
A canonical choice of $D_V^k$ is
\begin{equation}\label{eq:DV_nuclear_main}
  D_V^k[H_V]
  =
  U^k
  \begin{bmatrix}
    \Omega^{(1)}_k\circ S(\widehat H_1)
    +
    \Omega^{(2)}_k\circ T(\widehat H_1)
    &
    \Omega^{(3)}_k\circ \widehat H_2
  \end{bmatrix}
  (W^k)^\top,
\end{equation}
where $\circ$ denotes the Hadamard product. The coefficient matrices are defined by
\[
  (\Omega^{(1)}_k)_{ij}
  :=
  \begin{cases}
  \dfrac{s_i^k-s_j^k}{\sigma_i^k-\sigma_j^k},
  & \sigma_i^k\ne\sigma_j^k,\\[1.5ex]
  \mathbf 1_{\{\sigma_i^k>\kappa_N\}},
  & \sigma_i^k=\sigma_j^k,
  \end{cases}
  \qquad
  (\Omega^{(2)}_k)_{ij}
  :=
  \frac{s_i^k+s_j^k}{\sigma_i^k+\sigma_j^k},
  \qquad
  (\Omega^{(3)}_k)_{i\ell}
  :=
  \frac{s_i^k}{\sigma_i^k},
\]
with the convention that the last two ratios are set to zero when their denominators are zero.
When $n>q$, the same construction is applied to $(V^k)^\top$ and the result is transposed back.

Appendices~\ref{app:bsubdiff_chain_rule}--\ref{app:DB_DV_formulas} verify that \eqref{eq:Gk_selection_main} follows from the affine chain rule and that the operators $D_B^k$ and $D_V^k$ selected above are valid %
generalized Jacobians of $\prox_{\lambda\|\cdot\|_{2,1}}$ at $B^k$ and $\prox_\rho$ at $V^k$, respectively.

In practice, \eqref{eq:regularized_newton_main} need not be solved exactly.
For an approximate direction $\Delta Z^k$, %
consider the error
\[
  R^k
  :=
  \bigl(G^k+\mu_k I_{\mathcal H}\bigr)\Delta Z^k+F(Z^k).
\]
Given $0<\tau<1$, we require the computed direction to satisfy
\begin{equation}\label{eq:inexact_newton_residual}
  \|R^k\|_{\mathcal H}
  \le
  \tau
  \min\left\{
    1,\,
    \theta_k\|F(Z^k)\|_{\mathcal H}\|\Delta Z^k\|_{\mathcal H}
  \right\}.
\end{equation}
Even with this inexactness, solving the Newton equation \eqref{eq:regularized_newton_main} can be expensive, since its ambient dimension is $(p+n)q$.
We therefore exploit the block structure to obtain a reduced Newton system that is common to both choices of $\rho$, with $\rho$ entering only through $D_V^k$.

\subsection{Block form and reduced Newton system}
\label{subsec:reduced_newton_system}

We next reduce the regularized Newton equation \eqref{eq:regularized_newton_main} to a system involving only the direction of the residual block.
Write $\Delta Z^k = (\Delta B^k, \Delta V^k)$, and $F(Z^k)=(F_B^k,F_V^k)$. 
Then \eqref{eq:regularized_newton_main} has the block form
\begin{equation}\label{eq:block_newton_main}
\begin{pmatrix}
  G_{BB}^k+\mu_k I_B & G_{BV}^k\\
  G_{VB}^k & G_{VV}^k+\mu_k I_V
\end{pmatrix}
\begin{pmatrix}
  \Delta B^k\\
  \Delta V^k
\end{pmatrix}
=
-
\begin{pmatrix}
  F_B^k\\
  F_V^k
\end{pmatrix},
\end{equation}
where the operator blocks are given by
\begin{align*}
  G_{BB}^k[H_B]
  &=
  (-I_p+2X^\top MX)D_B^k[H_B]
  +(I_p-X^\top MX)H_B,\\
  G_{BV}^k[H_V]
  &=
  2X^\top M D_V^k[H_V]-X^\top M H_V,\\
  G_{VB}^k[H_B]
  &=
  2MXD_B^k[H_B]-MXH_B,\\
  G_{VV}^k[H_V]
  &=
  (-I_n+2M)D_V^k[H_V]+(I_n-M)H_V.
\end{align*}
Here $I_B$ and $I_V$ denote the identity operators on $\mathbb R^{p\times q}$ and $\mathbb R^{n\times q}$, respectively. 
This block representation is common %
in both multitask and multivariate square-root Lasso cases.
The only difference is the generalized Jacobian element $D_V^k$
associated with the proximal %
map
for the residual block.

We now exploit the rowwise structure of $D_B^k$ to eliminate the coefficient direction. 
Define
\[
  \mathcal A_k:=\{j:\|B^k_{j:}\|_2>\lambda\},
  \qquad
  \mathcal I_k:=\{1,\ldots,p\}\setminus \mathcal A_k,
  \qquad 
  X_{\mathcal A_k} = (X_{:j})_{j\in\mathcal{A}_k},
  ~
  X_{\mathcal I_k} = (X_{:j})_{j\in\mathcal{I}_k}.
\]
On an inactive row ($j\in \mathcal{I}_k$), $D_j^k=0$.
On the active rows, let
$D_{\mathcal A_k}^k$ be the rowwise generalized Jacobian operator induced by
$\{D_j^k:j\in\mathcal A_k\}$. Define
\[
  \mathcal K_{\mathcal A_k}^k:=(1+\mu_k)I-D_{\mathcal A_k}^k,\qquad
  \mathcal K_V^k:=(1+\mu_k)I-D_V^k,
\]
\[
  \Psi_{\mathcal S}^k:=F_{B,\mathcal S}^k-X_{\mathcal S}^\top F_V^k,
  \quad \mathcal S \in 
  \{\mathcal A_k,\mathcal I_k\},\qquad
  \Gamma_{\mathcal A_k}^k:=(\mathcal K_{\mathcal A_k}^k)^{-1}\Psi_{\mathcal A_k}^k,\quad
  \Gamma_{\mathcal I_k}^k:=(1+\mu_k)^{-1}\Psi_{\mathcal I_k}^k .
\]
Here $\mathcal K_{\mathcal A_k}^k$ is nonsingular for $\mu_k>0$.
Eliminating $\Delta B^k$ from \eqref{eq:block_newton_main} gives
\begin{align}
  \Delta B_{\mathcal A_k}^k
  &=
  -\Gamma_{\mathcal A_k}^k
  +
  (\mathcal K_{\mathcal A_k}^k)^{-1}
  X_{\mathcal A_k}^\top\mathcal K_V^k[\Delta V^k],
  \label{eq:recover_active_B_main}\\
  \Delta B_{\mathcal I_k}^k
  &=
  -\Gamma_{\mathcal I_k}^k
  +
  (1+\mu_k)^{-1}
  X_{\mathcal I_k}^\top\mathcal K_V^k[\Delta V^k].
  \label{eq:recover_inactive_B_main}
\end{align}
Substitution into the residual block yields
\begin{equation}\label{eq:reduced_newton_main}
  \widetilde{\mathcal T}_k[\Delta V^k]=\widetilde b^k,
  \qquad
  \Delta V^k\in\mathbb R^{n\times q},
\end{equation}
where
$\alpha_k=(1+2\mu_k)/(1+\mu_k)$ and
$N_k=((1+2\mu_k)M-\mu_k I_n)/(1+\mu_k)$,
\begin{equation}\label{eq:reduced_operator_main}
  \widetilde{\mathcal T}_k[H_V]
  :=
  \mu_kH_V
  +
  \alpha_k
  MX_{\mathcal A_k}D_{\mathcal A_k}^k
  (\mathcal K_{\mathcal A_k}^k)^{-1}
  X_{\mathcal A_k}^\top\mathcal K_V^k[H_V]
  +
  N_kD_V^k[H_V],
\end{equation}
and
\begin{equation}\label{eq:reduced_rhs_main}
  \widetilde b^k
  :=
  -F_V^k
  +
  MX_{\mathcal A_k}(2D_{\mathcal A_k}^k-I)\Gamma_{\mathcal A_k}^k
  -
  MX_{\mathcal I_k}\Gamma_{\mathcal I_k}^k .
\end{equation}

After solving \eqref{eq:reduced_newton_main}, the coefficient direction is
recovered from \eqref{eq:recover_active_B_main}--\eqref{eq:recover_inactive_B_main}.
Thus, for both %
multitask and multivariate cases,
the main Newton solve is reduced from the full $(p+n)q$-dimensional space to the $nq$-dimensional residual space.
When the active row set is small, as is typical %
in sparse regression,
the common reduced system can be reduced further.
The %
multitask
case uses the active coefficient rows, while the %
multivariate
case can also exploit the active singular-value structure of the residual block.
The derivation of \eqref{eq:recover_active_B_main}--\eqref{eq:reduced_newton_main} is given in Appendix~\ref{app:common_active_reduction}, and the auxiliary systems are described in Appendices~\ref{app:structured_newton_fro}--\ref{app:structured_newton_nuclear}.

\subsection{Safeguarded iteration}

Given the reduced Newton direction $\Delta Z^k$, we first test trial points $U^k(\alpha)=Z^k+\alpha\Delta Z^k$ for $\alpha\in\{1,\delta,\delta^2,\ldots\}$.
With $\xi_0=\|F(Z^0)\|_{\mathcal H}$, the first trial point satisfying
\begin{equation}\label{eq:newton_accept_main}
  \|F(U^k(\alpha))\|_{\mathcal H}\le \nu\xi_k
\end{equation}
is accepted and denoted by $\widehat U^k$, with update
\begin{equation}\label{eq:newton_update_main}
  Z^{k+1}=\widehat U^k,
  \qquad
  \xi_{k+1}=\|F(\widehat U^k)\|_{\mathcal H},
  \qquad
  \theta_{k+1}=\theta_k .
\end{equation}
If no trial point is accepted, we use the safeguard steps of
\citep{xiao2018regularized}. 
Let $U^k:=Z^k+\Delta Z^k$ and define
\begin{equation}\label{eq:rho_main}
  \rho_k
  :=
  \frac{-\langle F(U^k),\Delta Z^k\rangle_{\mathcal H}}
       {\|\Delta Z^k\|_{\mathcal H}^2}.
\end{equation}
When $\rho_k\ge\eta_1$, we consider the projection safeguard
\begin{equation}\label{eq:projection_safeguard_main}
  Z_{\rm proj}^k
  :=
  Z^k
  -
  \frac{\langle F(U^k),Z^k-U^k\rangle_{\mathcal H}}
       {\|F(U^k)\|_{\mathcal H}^2}
  F(U^k),
\end{equation}
and, if necessary, the fixed-point safeguard
\begin{equation}\label{eq:fixed_point_safeguard_main}
  Z_{\rm fp}^k
  :=
  Z^k-\beta F(Z^k),
  \qquad \beta\in(0,2).
\end{equation}
The safeguard update is
\begin{equation}\label{eq:safeguard_update_main}
  Z^{k+1}
  =
  \begin{cases}
  Z_{\rm proj}^k,
  & \rho_k\ge\eta_1
    \text{ and }
    \|F(Z_{\rm proj}^k)\|_{\mathcal H}\le \|F(Z^k)\|_{\mathcal H},
  \\[1mm]
  Z_{\rm fp}^k,
  & \rho_k\ge\eta_1
    \text{ and }
    \|F(Z_{\rm proj}^k)\|_{\mathcal H}> \|F(Z^k)\|_{\mathcal H},
  \\[1mm]
  Z^k,
  & \rho_k<\eta_1 .
  \end{cases}
\end{equation}
During a safeguard iteration, we keep $\xi_{k+1}=\xi_k$ and update
$\theta_k$ by
\begin{equation}\label{eq:theta_update_main}
  \theta_{k+1}\in
  \begin{cases}
  [\underline\theta,\theta_k),
  & \rho_k\ge\eta_2,\\[1mm]
  [\theta_k,\gamma_1\theta_k],
  & \eta_1\le \rho_k<\eta_2,\\[1mm]
  (\gamma_1\theta_k,\gamma_2\theta_k],
  & \rho_k<\eta_1,
  \end{cases}
\end{equation}
where $0<\eta_1\le\eta_2<1$, $1<\gamma_1\le\gamma_2$, and
$\underline\theta>0$.

Algorithm~\ref{alg:ASSN_final} summarizes the resulting iteration.

\begin{algorithm}[ht]
    \caption{Safeguarded regularized semismooth Newton method}
    \label{alg:ASSN_final}
    \small
    \KwIn{
        Parameters $0<\nu,\tau,\delta<1$, $0<\eta_1\le \eta_2<1$,
        $1<\gamma_1\le \gamma_2$, $\beta\in(0,2)$,
        $\underline{\theta}>0$, and $\theta_0\ge\underline{\theta}$.
    }

    Choose $Z^0\in\mathcal H$, and tolerance $\varepsilon>0$. Set $k\gets0$ and $\xi_0\gets\|F(Z^0)\|_{\mathcal H}$\;

    \While{$\|F(Z^k)\|_{\mathcal H}>\varepsilon$}{
        Choose $J^k$ by \eqref{eq:Jk_selection_main} and set
        $G^k=(I_{\mathcal H}-2\mathcal P)J^k+\mathcal P$\;

        Solve \eqref{eq:reduced_newton_main} approximately and recover
        $\Delta Z^k$ satisfying \eqref{eq:inexact_newton_residual}\;

        \eIf{some $U^k(\alpha)=Z^k+\alpha\Delta Z^k$,
        $\alpha\in\{1,\delta,\delta^2,\ldots\}$,
        satisfies \eqref{eq:newton_accept_main}}{
            Set $(Z^{k+1},\xi_{k+1},\theta_{k+1})$ by
            \eqref{eq:newton_update_main}\;
        }{
            Compute $\rho_k$ by \eqref{eq:rho_main} with
            $U^k=Z^k+\Delta Z^k$\;
            Set $Z^{k+1}$ by \eqref{eq:safeguard_update_main},
            $\xi_{k+1}\gets\xi_k$, and update $\theta_{k+1}$ by
            \eqref{eq:theta_update_main}\;
        }

        Set $k\gets k+1$\;
    }
\end{algorithm}

\subsection{Convergence guarantees}
By Theorem~\ref{thm:drs_residual_properties}, the DRS residual $F$ is strongly semismooth and monotone. 
Hence, by \citep[Theorem~3.4]{xiao2018regularized}, the sequence generated by Algorithm~\ref{alg:ASSN_final} satisfies
\[
  \lim_{k\to\infty}\|F(Z^k)\|_{\mathcal H}=0.
\]
Consequently, every accumulation point $\bar Z$ of $\{Z^k\}$ satisfies $F(\bar Z)=0$.

We next record the local convergence behavior. Let $Z^\ast=(B^\ast,V^\ast)$ be an accumulation point with $F(Z^\ast)=0$.
Assume the following threshold nondegeneracy condition
\begin{equation}\label{ass:fast_local_nondeg}
  \|B^\ast_{j:}\|_2\ne\lambda, \quad \forall j, \qquad
  \begin{cases}
  \|V^\ast\|_F\ne\kappa_F(:=1/\sqrt{nq}), & %
  \text{multitask case},
  \\
  \sigma_i(V^\ast)\ne\kappa_N (:= 1/\sqrt{nq(n\wedge q)}),\, \, \forall i, & %
  \text{multivariate case}.
  \end{cases}
\end{equation}
Condition \eqref{ass:fast_local_nondeg} ensures that the product proximal map $\prox_h$ is differentiable at $Z^\ast$ and thus the generalized Jacobian is a singleton. If we denote the latter by $J^\ast$, then $F$ is also differentiable at $Z^*$ (see Proposition \ref{prop:Bsubdiff_F_appendix_final}) and
its generalized Jacobian is given by
\begin{equation}\label{eq:Gstar}
    G^\ast=(I_{\mathcal H}-2\mathcal P)J^\ast+\mathcal P.
\end{equation}
The following theorem provides sufficient conditions for $G^\ast$ to be nonsingular.
\begin{theorem}
\label{thm:Gstar_nonsingular}
Let $\mathcal A^\ast:=\{j:\|B^\ast_{j:}\|_2>\lambda\}$, and suppose that $X_{\mathcal A^\ast}$ has full column rank.

For the multitask case, assume
\[
  \|V^\ast\|_F>\kappa_F,
  \qquad
  \operatorname{span}\{V^\ast\}\cap
  \operatorname{Range}(X_{\mathcal A^\ast})=\{0\}.
\]
For the multivariate case, assume
\[
  \mathcal S^\ast:=\{i:\sigma_i(V^\ast)>\kappa_N\}\ne\varnothing,
  \qquad
  \mathcal N_V^\ast\cap\operatorname{Range}(X_{\mathcal A^\ast})=\{0\},
  \qquad
  \ker(D_V^\ast)\cap\ker(X_{\mathcal A^\ast}^\top)=\{0\},
\]
where $\mathcal N_V^\ast$ is defined in \eqref{eq:resid_act_dir} in \S\ref{app:fast_local_convergence:nuclear}.
Then $G^\ast$ in \eqref{eq:Gstar} is nonsingular.
\end{theorem}

In Appendix~\ref{app:fast_local_convergence}, 
the full column rank assumption is relaxed to the restricted injectivity condition
\eqref{eq:restricted_injectivity}.
Under prediction consistency, Propositions~\ref{prop:frob_regime2_whp}
and \ref{prop:nuc_active_whp} show that
$\|V^\ast\|_F>\kappa_F$ and $\mathcal S^\ast\ne\varnothing$,
respectively, hold with probability tending to one.
Sufficient conditions for prediction consistency under sparse
high-dimensional scaling are discussed in
Remarks~\ref{rem:multitask} and ~\ref{rem:multivariate}.
Hence, under the conditions of Theorem~\ref{thm:Gstar_nonsingular} and the local boundedness of the Newton regularization parameters $\{\theta_k\}$,
\citep[Theorem~3.6]{xiao2018regularized} yields that, for all
sufficiently large $k$, the full Newton trial point with $\alpha=1$ is
accepted by \eqref{eq:newton_accept_main}. 
The safeguard steps are then inactive, and the iterates converge quadratically to $Z^\ast$.

%% file: section/4-experiment.tex
We evaluate the proposed regularized semismooth Newton method (RSSN) on synthetic multivariate regression problems and on a large-scale multi-omic dataset, comparing it with recent solvers tailored to the corresponding square-root Lasso models.
For the multitask square-root Lasso, we compare RSSN with the multivariate smoothed concomitant Lasso solver (SCL) of \citep{massias2020support}, %
which uses an alternating block-coordinate descent scheme.
For the multivariate square-root Lasso, we compare %
with the multivariate square-root Lasso solver (MSRL) of \citep{molstad2022new}, which combines a proximal-gradient method with an ADMM fallback.
For the univariate square-root Lasso, we compare RSSN with the latest solver of \cite{verdun2024fast}; the results are reported in Appendix~\ref{app:univariate_experiments} due to space constraints.

All comparisons use a common reference-solution protocol.
For each instance, we compute %
the solution that yields the smallest objective value
and measure convergence by the relative gap with respect to it in the corresponding square-root Lasso objective.
A run stops once the target tolerance is reached or the time limit is exceeded.
Detailed metric definitions, stopping rules, and implementation details are given in Appendix~\ref{app:evaluation_metrics}.

\subsection{Synthetic multivariate regression benchmarks}
\label{subsec:synthetic}

We consider synthetic multivariate response regression problems generated from $Y=XB_0+E$, where $E$ is the noise matrix.
In all settings, the rows of the design matrix $X$ are zero-mean Gaussian with Toeplitz covariance $[\Sigma_X]_{ij}=0.5^{|i-j|}$, and the columns are normalized so that $\|X_{:j}\|_2^2/n=1$.
The coefficient matrix $B_0$ is row-sparse, with $s$ nonzero rows.

For the multitask (Frobenius norm loss) experiments, the nonzero entries of $B_0$ are i.i.d. standard normal, and $E$ has i.i.d. Gaussian entries rescaled to achieve the target signal-to-noise ratio (SNR) $\|XB_0\|_F/\|E\|_F$.
Following \citep[Section~4.3]{massias2020support}, we vary the SNR level.
For the multivariate (nuclear norm loss) experiments, the nonzero rows are generated as $B_{0,j:}=0.1g_j$ with $g_j\sim N(0,I_q)$, and the rows of $E$ are zero-mean Gaussian with a cross-response covariance structure.
Following \citep[Section~5.2]{molstad2022new}, we report the varying-condition-number model in the main text.
The covariance model definitions and additional results are given in
Appendix~\ref{app:additional_nuclear_simulation}.
In all experiments, the tuning parameter $\lambda$ is fixed according to the theoretical choice specified for each simulation design.

\begin{figure}[htbp]
\centering
\includegraphics[width=0.96\textwidth]{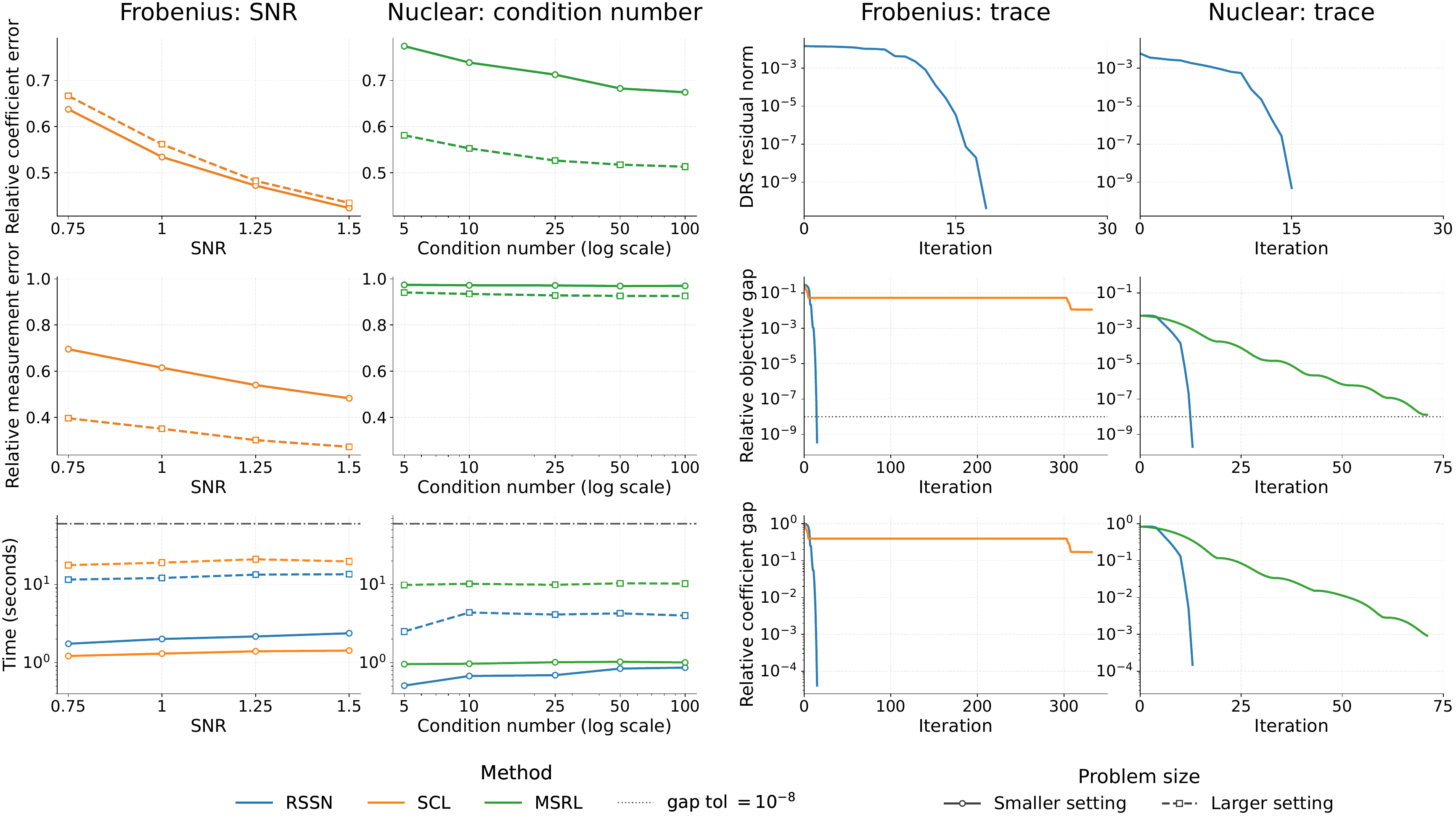}
\caption{
Synthetic benchmark results.
The first two columns summarize %
the statistical
accuracy and runtime for
the Frobenius and nuclear norm losses, %
while the last
two columns %
trace representative iteration paths.
Solid and dashed lines in the summary plots denote the smaller and
larger problem sizes.
The error curves for RSSN and the corresponding baselines nearly overlap across all settings, indicating comparable statistical accuracy.
}
\label{fig:sim_summary_trace}
\end{figure}

Figure~\ref{fig:sim_summary_trace} summarizes the %
benchmark
results. 
The first two columns report %
the statistical error of the final solution
and runtime averaged over 30 independent replications, while the last two columns show iteration-level convergence for one representative
replication. 
For the Frobenius norm loss, we use
$(n,p,q,s)=(50,1000,50,5)$ and $(100,2000,100,10)$. 
For the nuclear norm
loss, we use $(n,p,q,s)=(200,500,50,5)$ and
$(800,2000,200,20)$. 
For each loss, the smaller setting follows the corresponding prior simulation design, while the larger setting assesses scalability.

Across all settings, RSSN achieves statistical accuracy %
indistinguishable from
the corresponding baseline, as measured by relative coefficient error
and relative measurement error. 
The main difference is computational.
For the Frobenius norm loss, SCL is slightly faster in the smaller setting,
whereas RSSN is faster in the larger setting. 
For the nuclear norm loss, RSSN is faster than MSRL in both settings, with a more pronounced advantage at the larger scale. 
The trace plots help explain these gains.
RSSN reduces the DRS residual, relative objective gap, and relative coefficient gap much more quickly, reaching the reference objective level in far fewer iterations,
compensating for the heavier per-iteration cost. 

\subsection{Application to multi-omic data}
\label{subsec:real_data}

We evaluate RSSN on the liver hepatocellular carcinoma (LIHC) cohort from The Cancer Genome Atlas \cite{ally2017comprehensive}, using DNA methylation variables as predictors and mRNA expression levels as responses.
The largest configuration includes $100{,}000$ methylation features and $200$ expression responses, corresponding to $20$ million candidate regression coefficients, allowing us to assess the feasibility of high-accuracy cross-omic modeling at this scale.
For each $(p,q)$, we select the top $p$ methylation features and the top $q$ mRNA features by median absolute deviation across matched samples.
Across 30 independent replications, the data are split into training and test sets of sizes 250 and 117.
Following \cite{molstad2022new}, we select the tuning parameter by five-fold cross-validation using squared prediction error averaged over responses, and evaluate RSSN and the corresponding baseline at the same selected value.

\vspace{-0.5em}
\begin{table}[ht]
\centering
\caption{
Real-data runtime and convergence counts 
on the LIHC data over 30 replications.
Time is reported as the median wall-clock time to tolerance
in seconds, with time-limited runs treated as right-censored
at 300 seconds.
A dash indicates that the median time to tolerance
was not reached within 300 seconds, and OOM indicates an out-of-memory failure.
}
\vspace{0.3em}
\label{tab:real_data_summary}
\setlength{\tabcolsep}{4pt}
\small

\newcommand{\timepair}[2]{\makebox[3.5em][c]{#1}\,/\,\makebox[3.5em][c]{#2}}
\newcommand{\countpair}[2]{\makebox[2em][c]{#1}\,/\,\makebox[2em][c]{#2}}

\begin{tabular}{@{}rrcccc@{}}
\toprule
& & \multicolumn{2}{c}{Multitask square-root Lasso}
  & \multicolumn{2}{c}{Multivariate square-root Lasso} \\
\cmidrule(lr){3-4}\cmidrule(lr){5-6}
$p$ & $q$
& \shortstack{Time (sec)\\RSSN / SCL}
& \shortstack{Converged runs\\RSSN / SCL}
& \shortstack{Time (sec)\\RSSN / MSRL}
& \shortstack{Converged runs\\RSSN / MSRL} \\
\midrule
1000 & 50
& \timepair{15.1}{233.0}
& \countpair{30}{30}
& \timepair{23.7}{23.0}
& \countpair{30}{30} \\

1000 & 100
& \timepair{16.9}{144.7}
& \countpair{30}{30}
& \timepair{41.3}{72.7}
& \countpair{30}{30} \\

1000 & 200
& \timepair{17.0}{196.2}
& \countpair{30}{30}
& \timepair{120.1}{--}
& \countpair{30}{13} \\
\midrule

10000 & 50
& \timepair{47.9}{--}
& \countpair{30}{0}
& \timepair{52.2}{79.9}
& \countpair{30}{30} \\

10000 & 100
& \timepair{41.0}{--}
& \countpair{30}{0}
& \timepair{50.6}{191.3}
& \countpair{30}{26} \\

10000 & 200
& \timepair{51.0}{--}
& \countpair{30}{0}
& \timepair{256.0}{--}
& \countpair{16}{0} \\
\midrule

100000 & 50
& \timepair{112.8}{--}
& \countpair{30}{0}
& \timepair{74.4}{OOM}
& \countpair{30}{0} \\

100000 & 100
& \timepair{79.5}{--}
& \countpair{30}{0}
& \timepair{53.3}{OOM}
& \countpair{30}{0} \\

100000 & 200
& \timepair{88.4}{--}
& \countpair{30}{0}
& \timepair{116.1}{OOM}
& \countpair{30}{0} \\
\bottomrule
\end{tabular}
\end{table}

As in the synthetic experiments, RSSN achieves comparable test prediction error and training objective value when the baseline reaches the same optimization accuracy. 
However, similar predictive performance does not necessarily
imply that the target tolerance is reached.
Table~\ref{tab:real_data_summary} reports convergence counts and median times to tolerance under a 300-second time limit, while Appendices~\ref{app:real_data_traces}
and \ref{app:full_real_metrics}
provide representative convergence traces and full metrics, respectively.

For the multitask experiments, RSSN 
reaches the target tolerance
in all replications, whereas SCL 
does so only when
$p=1{,}000$.
For the multivariate experiments, RSSN is faster or
more reliable than MSRL in most settings, while MSRL degrades quickly with problem size and runs out of memory in all
cases with $p=100{,}000$. 
The $q=200$ multivariate settings remain the most challenging,
reflecting the response-dimension bottleneck of the nuclear norm loss.
Nevertheless, RSSN achieves higher convergence counts than MSRL across all $q=200$ settings.
Overall, RSSN 
more reliably reaches the target optimization accuracy %
and scales substantially better than the corresponding baselines, especially in the large-$p$ regimes.
These computational gains make repeated high-accuracy model fitting more practical for model selection, resampling, and stability assessment in large-scale cross-omic studies.

%% file: section/5-conclusion.tex
We developed a regularized semismooth Newton method that %
provides a unified algorithm for various flavors of square-root Lasso problems. Our
method solves the Douglas-Rachford fixed-point equation and combines
Newton steps with projection and fixed-point safeguards, yielding global and %
locally quadratic convergence under the stated regularity conditions.
By exploiting row sparsity and residual proximal structure, the main Newton system is
reduced from the full $(p+n)q$-dimensional variable space to the sample-response dimension $nq$.
Across %
extensive simulation studies and application to real-world multi-omic data, our method demonstrates the ability to obtain highly accurate solutions at substantially lower computational cost, especially for large problem instances.
These results %
exhibit the scalability of semismooth Newton approaches for high-dimensional nonsmooth regression problems with multiple responses.

%% file: appendix/proof/drs.tex
\section{Closed forms and basic properties of the DRS residual}
\label{app:drs_basic_properties}

\subsection{Closed forms of \texorpdfstring{$\Pi_{\mathcal C}$}{Pi}}
\label{app:closed_forms_general}

We compute the projection onto $\mathcal C$. 
Given $\bar Z=(\bar B,\bar V)\in\mathcal H$, $\Pi_{\mathcal C}(\bar Z)$ solves
\[
  \min_{B,V}
  \frac12\|B-\bar B\|_F^2+\frac12\|V-\bar V\|_F^2
  \quad
  \text{s.t.}
  \quad
  XB+V=Y.
\]
The KKT conditions give
\[
  B=\bar B-X^\top \Gamma,
  \qquad
  V=\bar V-\Gamma,
\]
where $\Gamma\in\mathbb R^{n\times q}$ satisfies
\[
  (XX^\top+I_n)\Gamma=X\bar B+\bar V-Y.
\]
Hence, with
\[
  M:=(XX^\top+I_n)^{-1},
\]
we obtain
\[
  \Pi_{\mathcal C}(\bar B,\bar V)
  =
  \bigl(
    \bar B-X^\top M(X\bar B+\bar V-Y),\
    \bar V-M(X\bar B+\bar V-Y)
  \bigr).
\]
Equivalently,
\[
  \Pi_{\mathcal C}(\bar Z)=\mathcal P(\bar Z)+c_\mathcal C,
  \qquad
  c_\mathcal C=(X^\top MY,MY),
\]
where $\mathcal P$ is the orthogonal projector onto
$\{(B,V)\in\mathcal H:XB+V=0\}$, namely
\[
  \mathcal P(B,V)
  =
  \bigl(B-X^\top M(XB+V),\ V-M(XB+V)\bigr).
\]
In particular, $\Pi_{\mathcal C}$ is an affine mapping on $\mathcal H$.

\subsection{Definitions and proof of Theorem~\ref{thm:drs_residual_properties}}
\label{app:regularity_definitions}

\subsubsection{Definitions}
Let $\mathcal O\subseteq\mathcal H$ be an open set and let
$\Phi:\mathcal O\to\mathcal H$ be locally Lipschitz continuous.
By Rademacher's theorem, $\Phi$ is differentiable almost everywhere. Let
$D_\Phi$ denote the set of differentiable points of $\Phi$ in $\mathcal O$.

\begin{definition}[Generalized Jacobian \cite{clarke1990optimization}]
\label{def:BS_general}
The \emph{Clarke generalized Jacobian} of $\Phi$ at $Z$ is defined by
\[
  \partial \Phi(Z)
  :=
  \operatorname{conv}
  \left\{
    \lim_{k\to\infty}\nabla \Phi(Z^k)
    \;\middle|\;
    Z^k\in D_\Phi,\ Z^k\to Z
  \right\},
\]
where the limit is taken in the operator norm and $\operatorname{conv}$
denotes the convex hull operation.
An element of $\partial\Phi(Z)$ is referred to as \emph{a} generalized Jacobian of $\Phi$ at $Z$.
\end{definition}

\begin{definition}[Semismoothness \cite{qi1993nonsmooth}]
\label{def:SS_general}
The map $\Phi$ is said to be \emph{semismooth} at $Z\in\mathcal O$ if all
directional derivatives
$\Phi'(Z;\Delta):=\lim_{t\downarrow0}\{\Phi(Z+t\Delta)-\Phi(Z)\}/t$ exist, and
for any $G\in\partial \Phi(Z+\Delta)$,
\[
  \|\Phi(Z+\Delta)-\Phi(Z)-G[\Delta]\|_{\mathcal H}
  =
  o(\|\Delta\|_{\mathcal H})
  \quad\text{as } \Delta\to0.
\]
Furthermore, $\Phi$ is \emph{strongly semismooth} at $Z$ if it is semismooth at
$Z$, and for any $G\in\partial \Phi(Z+\Delta)$,
\[
  \|\Phi(Z+\Delta)-\Phi(Z)-G[\Delta]\|_{\mathcal H}
  =
  O(\|\Delta\|_{\mathcal H}^2)
  \quad\text{as } \Delta\to0.
\]
The mapping $\Phi$ is said to be strongly semismooth on $\mathcal O$ if it is
strongly semismooth at every $Z\in\mathcal O$.
\end{definition}

\begin{definition}[Monotonicity and firm nonexpansiveness]
    A mapping $\Phi:\mathcal H\to\mathcal H$ is \emph{monotone} if
    \[
      \langle Z_1-Z_2,\Phi(Z_1)-\Phi(Z_2)\rangle_{\mathcal H}\ge0,
      \qquad Z_1,Z_2\in\mathcal H,
    \]
    and \emph{firmly nonexpansive} if
    \[
      \|\Phi(Z_1)-\Phi(Z_2)\|_{\mathcal H}^2
      \le
      \langle Z_1-Z_2,\Phi(Z_1)-\Phi(Z_2)\rangle_{\mathcal H},
      \qquad Z_1,Z_2\in\mathcal H.
    \]  
\end{definition}

\subsubsection{Proof of Theorem~\ref{thm:drs_residual_properties}}
\label{app:proof_drs_residual_properties}
\begin{proof}
By \eqref{eq:F_affine_p_main}, the dependence of $F$ on $Z$ is through the proximal map $\prox_h(Z)$ and affine terms only.
Hence the strong semismoothness of $F$ reduces to that of $\prox_h$.
Since $h$ is separable, $\prox_h(Z)=\bigl(\prox_{\lambda\|\cdot\|_{2,1}}(B),\prox_\rho(V)\bigr)$, where $\prox_{\lambda\|\cdot\|_{2,1}}$ is given by \eqref{eq:prox_l21_main}, and $\prox_\rho$ is given by \eqref{eq:prox_frob_main} or \eqref{eq:prox_nuclear_main} depending on the choice of $\rho$.
The mappings in \eqref{eq:prox_l21_main} and \eqref{eq:prox_frob_main} are strongly semismooth as proximal mappings of Euclidean norms \citep{yuan2018efficient}, and the mapping in \eqref{eq:prox_nuclear_main} is strongly semismooth as a spectral operator induced by the scalar soft-thresholding function \citep{ding2020spectral_semismooth}.
This property holds even when singular values are repeated
or equal to the threshold $\kappa_N$.
Hence $\prox_h$ is strongly semismooth. 
Therefore, the DRS fixed-point residual $F$ is strongly semismooth as well.

By \citep[Proposition~2.3]{xiao2018regularized}, the DRS residual is firmly
nonexpansive. Firm nonexpansiveness immediately implies monotonicity. Finally,
since $F$ is locally Lipschitz and monotone, \citep[Proposition~2.3(a)]{jiang1995local}
implies that every $G\in\partial F(Z)$ is positive semidefinite, namely $\langle H,G[H]\rangle_{\mathcal H}\ge0$, for $H\in\mathcal H$.
\end{proof}

%% file: appendix/proof/Jacobian.tex
\section{Generalized Jacobian of the DRS residual}
\label{app:generalized_jacobian}

\subsection{Chain-rule representation of the generalized Jacobian}
\label{app:bsubdiff_chain_rule}

This appendix provides the details behind the structured Newton direction summarized in Section~\ref{sec:assn}. 
We first derive the generalized Jacobian formula for the DRS residual, then record explicit choices of the block operators entering the generalized Jacobian for both choices of $\rho$.

Recall that
\[
  F(Z)
  =
  (I_{\mathcal H}-2\mathcal P)\prox_h(Z)+\mathcal P Z-c_{\mathcal C},
\]
where $\mathcal P$ is the orthogonal projection associated with the affine constraint set $\mathcal C$ and $c_{\mathcal C}\in\mathcal H$ is constant.

\begin{proposition}\label{prop:Bsubdiff_F_appendix_final}
For every $Z\in\mathcal H$,
\[
  \partial F(Z)
  =
  \Bigl\{(I_{\mathcal H}-2\mathcal P)J+\mathcal P:\ J\in\partial \prox_h(Z)\Bigr\}.
\]
\end{proposition}

\begin{proof}
Let $R:=I_{\mathcal H}-2\mathcal P$. Since $R^2=I_{\mathcal H}$,
differentiability of $F=R\prox_h+\mathcal P(\cdot)-c_{\mathcal C}$ at a point is equivalent to differentiability of $\prox_h$ there, and at such points
\[
  F'(Z)=R(\prox_h)'(Z)+\mathcal P.
\]
Taking limits along differentiability sequences
and their convex hulls gives the stated identity.
\end{proof}

\subsection{Explicit formulas for the generalized Jacobian blocks}
\label{app:DB_DV_formulas}

\subsubsection{Product structure of \texorpdfstring{$\partial \prox_h(Z)$}{partial prox h(Z)}}

Since $\prox_h(Z)=\bigl(\prox_{\lambda\|\cdot\|_{2,1}}(B),\,\prox_\rho(V)\bigr)$, with $\prox_{\lambda\|\cdot\|_{2,1}}$ and $\prox_\rho$ acting on separate blocks, the generalized Jacobian of $\prox_h$ admits block-diagonal selections.

\begin{proposition}\label{prop:Bsubdiff_product_appendix_final}
Let
\[
  \prox_h(Z)=\bigl(\prox_{\lambda\|\cdot\|_{2,1}}(B),\,\prox_\rho(V)\bigr),
\]
where $\prox_{\lambda\|\cdot\|_{2,1}}$ and $\prox_\rho$ are locally Lipschitz. If
\[
  D_B\in\partial \prox_{\lambda\|\cdot\|_{2,1}}(B),
  \qquad
  D_V\in\partial \prox_\rho(V),
\]
then the operator $J:\mathcal H\to\mathcal H$ defined by
\[
  J(H_B,H_V):=\bigl(D_B[H_B],\,D_V[H_V]\bigr)
\]
belongs to $\partial \prox_h(Z)$.
\end{proposition}

\begin{proof}
At differentiability points, the derivative of $\prox_h$
is block-diagonal
\[
  (\prox_h)'(Z)[(H_B,H_V)]
  =
  \bigl(
    (\prox_{\lambda\|\cdot\|_{2,1}})'(B)[H_B],
    (\prox_\rho)'(V)[H_V]
  \bigr).
\]
Since the two proximal mappings act on independent blocks,
the limiting Jacobians have the corresponding product structure.
Taking convex hulls yields that any
$D_B\in\partial\prox_{\lambda\|\cdot\|_{2,1}}(B)$
and $D_V\in\partial\prox_\rho(V)$
define a block-diagonal element of $\partial\prox_h(Z)$.
\end{proof}

\subsubsection{Explicit choice of \texorpdfstring{$D_B$}{DB}}

For $b\in\mathbb R^q$, define the block soft-thresholding map
\[
  s_\lambda(b):=\left(1-\frac{\lambda}{\|b\|_2}\right)_+b.
\]
For each row $b_j:=B_{j:}^\top$, define
\[
  D_j
  :=
  \begin{cases}
    \displaystyle
    \left(1-\frac{\lambda}{\|b_j\|_2}\right)I_q
    +
    \frac{\lambda}{\|b_j\|_2^3}b_jb_j^\top,
    & \|b_j\|_2>\lambda,\\[2ex]
    0_{q\times q},
    & \|b_j\|_2\le\lambda,
  \end{cases}
\]
and define $D_B:\mathbb R^{p\times q}\to\mathbb R^{p\times q}$ rowwise by
\[
  \bigl(D_B[H_B]\bigr)_{j:}
  :=
  \bigl(D_j[(H_B)_{j:}^\top]\bigr)^\top.
\]

\begin{lemma}\label{lem:DB_appendix_final}
The operator $D_B$ belongs to $\partial \prox_{\lambda\|\cdot\|_{2,1}}(B)$.
\end{lemma}

\begin{proof}
On active rows the formula is the classical derivative of Euclidean block
soft-thresholding; on rows with $\|b_j\|_2<\lambda$ the map is locally constant; and at $\|b_j\|_2=\lambda$ the zero operator is obtained as an inactive-side limiting generalized Jacobian. 
Applying this rowwise proves the claim.
\end{proof}

\subsubsection{Explicit choice of \texorpdfstring{$D_V$}{DV} in the multitask (Frobenius norm) case}

In the Frobenius-residual case,
\[
  \prox_\rho(V)=\left(1-\frac{\kappa_F}{\|V\|_F}\right)_+V,
  \qquad
  \kappa_F:=\frac{1}{\sqrt{nq}}.
\]
We choose $D_V\in\partial \prox_\rho(V)$ as follows:
\[
  D_V[H_V]
  :=
  \begin{cases}
    \displaystyle
    \left(1-\frac{\kappa_F}{\|V\|_F}\right)H_V
    +
    \frac{\kappa_F\,\langle V,H_V\rangle_F}{\|V\|_F^3}\,V,
    & \|V\|_F>\kappa_F,\\[2ex]
    0_{n\times q},
    & \|V\|_F\le \kappa_F.
  \end{cases}
\]

\begin{lemma}\label{lem:DV_frob_appendix_final}
The operator $D_V$ defined above belongs to $\partial \prox_\rho(V)$.
\end{lemma}

\begin{proof}
This is the derivative of $\prox_\rho(V)$ on
$\{\|V\|_F>\kappa_F\}$, the zero derivative on $\{\|V\|_F<\kappa_F\}$, and the
inactive-side limiting generalized Jacobian at $\|V\|_F=\kappa_F$.
\end{proof}

\subsubsection{Explicit choice of \texorpdfstring{$D_V$}{DV} in the multivariate (nuclear norm) case}
Let
\[
   \prox_\rho(V)=\prox_{\kappa_N\|\cdot\|_*}(V),
  \qquad
  \kappa_N:=\frac{1}{\sqrt{nq(n\wedge q)}},
\]
be the singular-value-thresholding operator. Assume first that $n\le q$, and let
\[
  V
  =
  U
  \begin{bmatrix}
    \operatorname{Diag}(\sigma) & 0
  \end{bmatrix}
  W^\top
\]
be a full singular value decomposition, with singular values
\[
  \sigma_1\ge\cdots\ge \sigma_n\ge0.
\]
Write $W=[W_1\ W_2]$, where $W_1\in\mathbb R^{q\times n}$ and $W_2\in\mathbb R^{q\times(q-n)}$.
Define $s_i:=(\sigma_i-\kappa_N)_+$ and, for $H_V\in\mathbb R^{n\times q}$,
\[
  \widehat H_1:=U^\top H_V W_1,
  \qquad
  \widehat H_2:=U^\top H_V W_2.
\]
For a square matrix $A$, let
\[
  S(A):=\frac{A+A^\top}{2},
  \qquad
  T(A):=\frac{A-A^\top}{2}.
\]
Then define $D_V$ by
\[
  D_V[H_V]
  :=
  U
  \begin{bmatrix}
    \Omega^{(1)}\circ S(\widehat H_1)
    +
    \Omega^{(2)}\circ T(\widehat H_1)
    &
    \Omega^{(3)}\circ \widehat H_2
  \end{bmatrix}
  W^\top,
\]
where the coefficient arrays are given entrywise by
\[
  \Omega^{(1)}_{ij}
  :=
  \begin{cases}
    \dfrac{s_i-s_j}{\sigma_i-\sigma_j}, & \sigma_i\neq \sigma_j,\\[1.5ex]
    1, & \sigma_i=\sigma_j>\kappa_N,\\
    0, & \sigma_i=\sigma_j\le \kappa_N,
  \end{cases}
\]
\[
  \Omega^{(2)}_{ij}
  :=
  \begin{cases}
    \dfrac{s_i+s_j}{\sigma_i+\sigma_j}, & \sigma_i+\sigma_j>0,\\[1.5ex]
    0, & \sigma_i=\sigma_j=0,
  \end{cases}
\qquad
  \Omega^{(3)}_{i\ell}
  :=
  \begin{cases}
    \dfrac{s_i}{\sigma_i}, & \sigma_i>0,\\
    0, & \sigma_i=0.
  \end{cases}
\]

\begin{lemma}\label{lem:DV_nuclear_appendix_final}
Assume $n\le q$. Then the operator $D_V$ defined above belongs to
$\partial \prox_\rho(V)$. 
\end{lemma}

\begin{proof}
Let $\phi(t):=(t-\kappa_N)_+$ for $t\ge0$. Then
$\prox_\rho=\prox_{\kappa_N\|\cdot\|_*}$ is the spectral operator obtained by applying
$\phi$ to the singular values of $V$:
\[
  \prox_\rho(V)
  =
  U
  \begin{bmatrix}
    \operatorname{Diag}(\phi(\sigma)) & 0
  \end{bmatrix}
  W^\top .
\]
At a point where the positive singular values are distinct
and none equals the threshold $\kappa_N$, the spectral operator
$\prox_\rho$ is differentiable. Its Fr\'echet derivative
has the standard divided-difference form
\[
  H_V
  \mapsto
  U
  \begin{bmatrix}
    \Omega^{(1)}\circ S(\widehat H_1)
    +
    \Omega^{(2)}\circ T(\widehat H_1)
    &
    \Omega^{(3)}\circ \widehat H_2
  \end{bmatrix}
  W^\top,
\]
where the entries of the three coefficient arrays are
\[
  \Omega^{(1)}_{ij}
  =
  \frac{\phi(\sigma_i)-\phi(\sigma_j)}{\sigma_i-\sigma_j},
  \qquad
  \Omega^{(2)}_{ij}
  =
  \frac{\phi(\sigma_i)+\phi(\sigma_j)}{\sigma_i+\sigma_j},
  \qquad
  \Omega^{(3)}_{i\ell}
  =
  \frac{\phi(\sigma_i)}{\sigma_i},
\]
whenever the denominators are nonzero. This is the standard divided-difference
formula for the Fr\'echet derivative of singular-value spectral operators; see
\citep[Theorem~3]{ding2018spectral}.

It remains to justify the entries at repeated singular values
and at the threshold $\kappa_N$.
We obtain the selected generalized Jacobian element by taking
limits of the above derivatives along differentiability points
$V^\nu\to V$, with singular values $\sigma_i^\nu$. If
$\sigma_i=\sigma_j>\kappa_N$, then both singular values remain active
under nearby perturbations and
\[
  \frac{\phi(\sigma_i^\nu)-\phi(\sigma_j^\nu)}
       {\sigma_i^\nu-\sigma_j^\nu}
  \to 1.
\]
If $\sigma_i=\sigma_j\le\kappa_N$, we select the inactive-side
limiting element, so the same divided difference tends to $0$.
This gives the stated convention for $\Omega^{(1)}$.
The formula for $\Omega^{(2)}$ follows by an analogous
limit with the sum in the denominator; when
$\sigma_i=\sigma_j=0$, we again take the inactive-side limit
and obtain $0$.
Finally, $\Omega^{(3)}$ is the limit of
$\phi(\sigma_i^\nu)/\sigma_i^\nu$;
it equals $s_i/\sigma_i$ for $\sigma_i>0$ and is set to $0$
at $\sigma_i=0$ by the inactive-side convention.

These limits can be obtained simultaneously by perturbing
repeated singular values to be distinct, with those equal to
$\kappa_N$ approaching from below, while keeping the singular
vectors fixed.
Therefore, the displayed operator is a limiting Jacobian of
$\prox_\rho$ and hence belongs to $\partial\prox_\rho(V)$.
\end{proof}

When $n>q$, we use transposition.

\begin{proposition}\label{prop:transpose_appendix_final}
If $n>q$, then
\[
  \partial\prox_\rho(V)
  =
  \left\{
    \mathcal T\circ\widetilde D\circ\mathcal T:
    \widetilde D\in
    \partial\prox_{\kappa_N\|\cdot\|_*}(V^\top)
  \right\},
\]
where $\mathcal T(H)=H^\top$ and the proximal mapping
on the right acts on $\mathbb R^{q\times n}$.
\end{proposition}

\begin{proof}
The result follows from
\[
  \prox_\rho(V)
  =
  \bigl(\prox_{\kappa_N\|\cdot\|_*}(V^\top)\bigr)^\top
\]
and the chain rule for generalized Jacobians.
\end{proof}

\subsubsection{Generalized Jacobian element used in the algorithm}
\label{app:explicit_Gk_choice}

Given $Z^k=(B^k,V^k)$, we choose
\[
  D_B^k\in\partial \prox_{\lambda\|\cdot\|_{2,1}}(B^k),
  \qquad
  D_V^k\in\partial \prox_\rho(V^k),
\]
by Lemmas~\ref{lem:DB_appendix_final}, \ref{lem:DV_frob_appendix_final}, and
\ref{lem:DV_nuclear_appendix_final}, together with
Proposition~\ref{prop:transpose_appendix_final} when $n>q$.

Define
\begin{equation}\label{eq:Jk_appendix_final}
  J^k(H_B,H_V)
  :=
  \bigl(D_B^k[H_B],D_V^k[H_V]\bigr).
\end{equation}
By Proposition~\ref{prop:Bsubdiff_product_appendix_final},
\[
  J^k\in\partial \prox_h(Z^k).
\]
Finally, by Proposition~\ref{prop:Bsubdiff_F_appendix_final}, the affine chain rule gives
\begin{equation}\label{eq:Gk_appendix_final}
  G^k
  :=
  (I_{\mathcal H}-2\mathcal P)J^k+\mathcal P
  \in \partial F(Z^k).
\end{equation}
This is the generalized Jacobian element used in \eqref{eq:Gk_selection_main}.

%% file: appendix/proof/Newt_Fro.tex
\section{Common active-row reduction and auxiliary Newton systems}

This appendix details the active-row elimination used to construct the structured Newton direction summarized in Section~\ref{sec:assn}.
The reduction is common to both the multitask and multivariate square-root Lasso formulations. 
We first derive the common reduced system and then specialize it to the multitask and multivariate cases, describing the corresponding auxiliary systems.

\subsection{Common active-row reduction}
\label{app:common_active_reduction}

Define
\[
  \mathcal A_k
  :=
  \{j\in\{1,\dots,p\}: \|B_{j:}^k\|_2>\lambda\},
  \qquad
  \mathcal I_k
  :=
  \{1,\dots,p\}\setminus\mathcal A_k .
\]
Using the active/inactive block ordering, write
\[
  \Delta B^k
  =
  \begin{bmatrix}
    \Delta B_{\mathcal A_k}^k\\
    \Delta B_{\mathcal I_k}^k
  \end{bmatrix},
  \qquad
  F_B^k
  =
  \begin{bmatrix}
    F_{B,\mathcal A_k}^k\\
    F_{B,\mathcal I_k}^k
  \end{bmatrix},
  \qquad
  X=\bigl[X_{\mathcal A_k}\ \ X_{\mathcal I_k}\bigr].
\]
Here and below, subscripts of $B$-block quantities denote the corresponding row submatrices, while $X_{\mathcal A_k}$ and $X_{\mathcal I_k}$ denote the corresponding predictor column submatrices.

On the active rows, let
\[
  \bigl(D_{\mathcal A_k}^k[H]\bigr)_{j:}
  :=
  H_{j:}D_j^k,
  \qquad
  j\in\mathcal A_k,
\]
where
\[
  D_j^k
  =
  \left(1-\frac{\lambda}{r_j^k}\right)I_q
  +
  \frac{\lambda}{r_j^k}(u_j^k)^\top u_j^k,
  \qquad
  r_j^k:=\|B_{j:}^k\|_2,
  \qquad
  u_j^k:=\frac{B_{j:}^k}{\|B_{j:}^k\|_2}.
\]
This is the row-vector form of the block soft-thresholding Jacobian recorded in
Appendix~\ref{app:DB_DV_formulas}. Thus
\[
  D_B^k[\Delta B^k]
  =
  \begin{bmatrix}
    D_{\mathcal A_k}^k[\Delta B_{\mathcal A_k}^k]\\
    0
  \end{bmatrix}.
\]

For a fixed residual generalized Jacobian element $D_V^k$, define
\[
  \mathcal K_{\mathcal A_k}^k:=(1+\mu_k)I-D_{\mathcal A_k}^k,
  \qquad
  \mathcal K_V^k:=(1+\mu_k)I-D_V^k,
  \qquad
  \mathcal L_{\mathcal A_k}^k:=2D_{\mathcal A_k}^k-I,
\]
and
\[
  \Psi_{\mathcal A_k}^k
  :=
  F_{B,\mathcal A_k}^k-X_{\mathcal A_k}^\top F_V^k,
  \qquad
  \Psi_{\mathcal I_k}^k
  :=
  F_{B,\mathcal I_k}^k-X_{\mathcal I_k}^\top F_V^k .
\]
At a nonterminated iteration, $\mu_k>0$. 
For $j\in\mathcal A_k$, $D_j^k$ has eigenvalues $1$ and $1-\lambda/\|B_{j:}^k\|_2$.
Thus $(1+\mu_k)I-D_j^k$ has eigenvalues $\mu_k$ and $\mu_k+\lambda/\|B_{j:}^k\|_2$.
Consequently, $\mathcal K_{\mathcal A_k}^k$ is self-adjoint positive definite and invertible.

Subtracting the $X_{\mathcal A_k}^\top$- and
$X_{\mathcal I_k}^\top$-multiples of the $V$-block equation in
\eqref{eq:block_newton_main} from the two row blocks of the $B$-equation gives
\begin{subequations}\label{eq:app:common:elim}
\begin{align}
  \mathcal K_{\mathcal A_k}^k[\Delta B_{\mathcal A_k}^k]
  -
  X_{\mathcal A_k}^\top\mathcal K_V^k[\Delta V^k]
  &=
  -\Psi_{\mathcal A_k}^k,
  \\
  (1+\mu_k)\Delta B_{\mathcal I_k}^k
  -
  X_{\mathcal I_k}^\top\mathcal K_V^k[\Delta V^k]
  &=
  -\Psi_{\mathcal I_k}^k .
\end{align}
\end{subequations}
Hence the coefficient direction is recovered from the residual direction by
\begin{align}
  \Delta B_{\mathcal A_k}^k
  &=
  -
  (\mathcal K_{\mathcal A_k}^k)^{-1}\Psi_{\mathcal A_k}^k
  +
  (\mathcal K_{\mathcal A_k}^k)^{-1}
  X_{\mathcal A_k}^\top\mathcal K_V^k[\Delta V^k],
  \label{eq:app:common:dBA}\\
  \Delta B_{\mathcal I_k}^k
  &=
  -
  (1+\mu_k)^{-1}\Psi_{\mathcal I_k}^k
  +
  (1+\mu_k)^{-1}
  X_{\mathcal I_k}^\top\mathcal K_V^k[\Delta V^k].
  \label{eq:app:common:dBI}
\end{align}

Substituting \eqref{eq:app:common:dBA}--\eqref{eq:app:common:dBI} into the
$V$-block equation yields the reduced residual equation
\begin{equation}\label{eq:app:common:reduced}
  \widetilde{\mathcal T}_k[\Delta V^k]=\widetilde b^k .
\end{equation}
Let
\begin{equation}\label{eq:app:common:CA}
  \mathcal C_{\mathcal A_k}^k
  :=
  (1+2\mu_k)D_{\mathcal A_k}^k
  (\mathcal K_{\mathcal A_k}^k)^{-1}.
\end{equation}
Using
\[
  X_{\mathcal I_k}X_{\mathcal I_k}^\top
  =
  XX^\top-X_{\mathcal A_k}X_{\mathcal A_k}^\top,
  \qquad
  MXX^\top=I-M,
\]
and
\[
  \mathcal L_{\mathcal A_k}^k
  (\mathcal K_{\mathcal A_k}^k)^{-1}
  =
  \frac{1}{1+\mu_k}
  \bigl(\mathcal C_{\mathcal A_k}^k-I\bigr),
\]
the reduced operator can be written as
\begin{equation}\label{eq:app:common:T}
  \widetilde{\mathcal T}_k[H]
  =
  \mu_k H
  +
  \frac{1}{1+\mu_k}
  MX_{\mathcal A_k}\mathcal C_{\mathcal A_k}^k
  X_{\mathcal A_k}^\top\mathcal K_V^k[H]
  +
  \frac{1}{1+\mu_k}
  \bigl((1+2\mu_k)M-\mu_k I_n\bigr)D_V^k[H].
\end{equation}
The right-hand side is
\begin{equation}\label{eq:app:common:rhs}
  \widetilde b^k
  :=
  -F_V^k
  +
  MX_{\mathcal A_k}\mathcal L_{\mathcal A_k}^k
  (\mathcal K_{\mathcal A_k}^k)^{-1}\Psi_{\mathcal A_k}^k
  -
  (1+\mu_k)^{-1}MX_{\mathcal I_k}\Psi_{\mathcal I_k}^k.
\end{equation}
Once \eqref{eq:app:common:reduced} is solved, the full Newton direction is
obtained from \eqref{eq:app:common:dBA}--\eqref{eq:app:common:dBI}.

\subsection{Multitask square-root Lasso}
\label{app:structured_newton_fro}

Let $\kappa_F:=1/\sqrt{nq}$. In the Frobenius residual case, the generalized
Jacobian selection used in the algorithm has two regimes.

\paragraph{Regime 1: $\|V^k\|_F\le\kappa_F$.}
We take $D_V^k=0$. Then
\[
  \mathcal K_V^k=(1+\mu_k)I
\]
and \eqref{eq:app:common:T} reduces to
\begin{equation}\label{eq:app:frob:T1}
  \widetilde{\mathcal T}_k^{(1)}[H]
  =
  \mu_k H
  +
  MX_{\mathcal A_k}\mathcal C_{\mathcal A_k}^k
  X_{\mathcal A_k}^\top H.
\end{equation}
The right-hand side is the common vector in \eqref{eq:app:common:rhs}, which we
denote by
\[
  \widetilde b_k^{(1)}:=\widetilde b^k.
\]
The recovery formulas become
\begin{align}
  \Delta B_{\mathcal A_k}^k
  &=
  -
  (\mathcal K_{\mathcal A_k}^k)^{-1}\Psi_{\mathcal A_k}^k
  +
  (1+\mu_k)
  (\mathcal K_{\mathcal A_k}^k)^{-1}X_{\mathcal A_k}^\top\Delta V^k,
  \label{eq:app:frob:dBA1}\\
  \Delta B_{\mathcal I_k}^k
  &=
  -
  (1+\mu_k)^{-1}\Psi_{\mathcal I_k}^k
  +
  X_{\mathcal I_k}^\top\Delta V^k.
  \label{eq:app:frob:dBI1}
\end{align}

\paragraph{Regime 2: $\|V^k\|_F>\kappa_F$.}
Let
\[
  U_k:=\frac{V^k}{\|V^k\|_F},
  \qquad
  \zeta_k:=1-\frac{1}{\sqrt{nq}\,\|V^k\|_F},
  \qquad
  \omega_k:=\frac{1}{\sqrt{nq}\,\|V^k\|_F}.
\]
Then
\[
  D_V^k[H]
  =
  \zeta_k H
  +
  \omega_k\langle U_k,H\rangle_F U_k,
  \qquad
  H\in\mathbb R^{n\times q}.
\]
With
\[
  \delta_k:=(1+\mu_k)-\zeta_k,
\]
we have
\[
  \mathcal K_V^k[H]
  =
  \delta_k H-\omega_k\langle U_k,H\rangle_F U_k .
\]
Therefore \eqref{eq:app:common:T} becomes
\begin{equation}\label{eq:app:frob:Ttilde2}
  \widetilde{\mathcal T}_k^{(2)}[H]
  =
  \mathcal A_{0,k}[H]
  +
  \frac{\delta_k}{1+\mu_k}
  M X_{\mathcal A_k}\mathcal C_{\mathcal A_k}^k
  X_{\mathcal A_k}^\top H
  +
  \omega_k\langle U_k,H\rangle_F q_k,
\end{equation}
where
\[
  \mathcal A_{0,k}[H]
  :=
  a_k H+b_k MH,
  \qquad
  a_k:=\frac{\mu_k\delta_k}{1+\mu_k},
  \qquad
  b_k:=\frac{1+2\mu_k}{1+\mu_k}\zeta_k,
\]
and
\[
  q_k
  :=
  -
  \frac{\mu_k}{1+\mu_k}U_k
  +
  \frac{1+2\mu_k}{1+\mu_k}MU_k
  -
  \frac{1}{1+\mu_k}
  M X_{\mathcal A_k}
  \Bigl(\mathcal C_{\mathcal A_k}^k[X_{\mathcal A_k}^\top U_k]\Bigr).
\]
The right-hand side is again the common vector in \eqref{eq:app:common:rhs}, and
we write
\[
  \widetilde b_k^{(2)}:=\widetilde b^k.
\]
The superscript on $\widetilde b_k^{(r)}$ only records the regime-specific operator with which the right-hand side is paired.
The coefficient blocks are recovered from \eqref{eq:app:common:dBA}--\eqref{eq:app:common:dBI}.

\subsubsection{Woodbury realization in Regime 1}

Since $D_V^k=0$, the reduced operator in \eqref{eq:app:frob:T1} has the form
\[
  \widetilde{\mathcal T}_k^{(1)}
  =
  \mu_k I
  +
  M X_{\mathcal A_k}\mathcal C_{\mathcal A_k}^k
  X_{\mathcal A_k}^\top .
\]
Since $\mathcal C_{\mathcal A_k}^k$ is constructed
rowwise from the commuting self-adjoint positive
definite operators $D_{\mathcal A_k}^k$ and
$(\mathcal K_{\mathcal A_k}^k)^{-1}$,
it admits a unique rowwise self-adjoint positive
definite square root, denoted by
$\mathcal R_{\mathcal A_k}^k$.

Define
\[
  \mathcal U_k^{(1)}:
  \mathbb R^{|\mathcal A_k|\times q}\to \mathbb R^{n\times q},
  \qquad
  \mathcal V_k^{(1)}:
  \mathbb R^{n\times q}\to \mathbb R^{|\mathcal A_k|\times q}
\]
by
\[
  \mathcal U_k^{(1)}[W]
  :=
  M X_{\mathcal A_k}\bigl(\mathcal R_{\mathcal A_k}^k[W]\bigr),
  \qquad
  \mathcal V_k^{(1)}[H]
  :=
  \mathcal R_{\mathcal A_k}^k[X_{\mathcal A_k}^\top H].
\]
Then
\[
  \widetilde{\mathcal T}_k^{(1)}
  =
  \mu_k I+\mathcal U_k^{(1)}\mathcal V_k^{(1)}.
\]
Let
\[
  y^k:=\mu_k^{-1}\widetilde b_k^{(1)}.
\]
By the Woodbury identity,
\[
  \Delta V^k
  =
  y^k-\mu_k^{-1}\mathcal U_k^{(1)}[W^k],
\]
where $W^k\in\mathbb R^{|\mathcal A_k|\times q}$ solves
\[
  \mathcal S_k^{(1)}W^k
  =
  \mathcal V_k^{(1)}[y^k],
  \qquad
  \mathcal S_k^{(1)}
  :=
  I+\mu_k^{-1}\mathcal V_k^{(1)}\mathcal U_k^{(1)} .
\]
After rowwise vectorization, this is a dense system of dimension $|\mathcal A_k|q$.
Once $\Delta V^k$ is obtained, the coefficient blocks are recovered from
\eqref{eq:app:frob:dBA1}--\eqref{eq:app:frob:dBI1}.

\subsubsection{Woodbury realization in Regime 2}

The base operator $\mathcal A_{0,k}$ in \eqref{eq:app:frob:Ttilde2} has an explicit inverse. 
In Regime~2, $\zeta_k>0$ and $\delta_k>0$. 
Since $\mu_k>0$ at nonterminated iterations, $a_k>0$ and $b_k>0$, so
$\mathcal A_{0,k}$ is invertible. 
Let
\[
  XX^\top = Q\Lambda Q^\top,
  \qquad
  \Lambda=\diag(\lambda_1,\ldots,\lambda_r),
\]
where $r=\operatorname{rank}(X)$ and $Q\in\mathbb R^{n\times r}$ has
orthonormal columns. 
Since
\[
  M
  =
  Q\,\diag\!\left(\frac{1}{1+\lambda_1},\ldots,
  \frac{1}{1+\lambda_r}\right)Q^\top
  +
  (I_n-QQ^\top),
\]
we have, for any $H\in\mathbb R^{n\times q}$,
\[
  \mathcal A_{0,k}^{-1}[H]
  =
  \frac{1}{a_k+b_k}H
  +
  Q\,\Gamma_k\,Q^\top H,
\]
where
\[
  \Gamma_k
  :=
  \diag\!\left(
    \frac{1}{a_k+b_k/(1+\lambda_1)}-\frac{1}{a_k+b_k},
    \ldots,
    \frac{1}{a_k+b_k/(1+\lambda_r)}-\frac{1}{a_k+b_k}
  \right).
\]

As $\mathcal C_{\mathcal A_k}^k$ is a rowwise self-adjoint positive operator, let $\mathcal R_{\mathcal A_k}^k$ denote its rowwise self-adjoint positive square root.
Define
\[
  \widehat{\mathcal R}_{\mathcal A_k}^k
  :=
  \left(\frac{\delta_k}{1+\mu_k}\right)^{1/2}
  \mathcal R_{\mathcal A_k}^k.
\]
Introduce
\[
  \mathcal U_k:
  \mathbb R^{|\mathcal A_k|\times q}\times\mathbb R
  \to
  \mathbb R^{n\times q},
  \qquad
  \mathcal V_k:
  \mathbb R^{n\times q}
  \to
  \mathbb R^{|\mathcal A_k|\times q}\times\mathbb R
\]
by
\begin{align*}
  \mathcal U_k(W,s)
  &:=
  M X_{\mathcal A_k}\bigl(\widehat{\mathcal R}_{\mathcal A_k}^k[W]\bigr)
  +
  s\,q_k,\\
  \mathcal V_k[H]
  &:=
  \Bigl(
    \widehat{\mathcal R}_{\mathcal A_k}^k[X_{\mathcal A_k}^\top H],\
    \omega_k\langle U_k,H\rangle_F
  \Bigr).
\end{align*}
Then
\[
  \widetilde{\mathcal T}_k^{(2)}
  =
  \mathcal A_{0,k}+\mathcal U_k\mathcal V_k.
\]
Let
\[
  y^k:=\mathcal A_{0,k}^{-1}[\widetilde b_k^{(2)}].
\]
The Woodbury identity gives
\[
  \Delta V^k
  =
  y^k
  -
  \mathcal A_{0,k}^{-1}\bigl[\mathcal U_k(W^k,s^k)\bigr],
\]
where $(W^k,s^k)\in\mathbb R^{|\mathcal A_k|\times q}\times\mathbb R$ solves
\[
  \mathcal S_k^{(2)}(W^k,s^k)
  =
  \mathcal V_k[y^k],
  \qquad
  \mathcal S_k^{(2)}
  :=
  I+\mathcal V_k\mathcal A_{0,k}^{-1}\mathcal U_k.
\]
After rowwise vectorization, this is a dense system of dimension
$|\mathcal A_k|q+1$. 
Finally, recover $\Delta B_{\mathcal A_k}^k$ and $\Delta B_{\mathcal I_k}^k$ from \eqref{eq:app:common:dBA}--\eqref{eq:app:common:dBI}.

The auxiliary Woodbury realization above shows the additional structure available in the Frobenius case. 
The numerical experiments in the main text solve the common $nq$-dimensional reduced system by GMRES unless otherwise stated.

%% file: appendix/proof/Newt_nuclear.tex
\subsection{Multivariate square-root Lasso}
\label{app:structured_newton_nuclear}

The only additional ingredient is the spectral structure of the singular-value-thresholding generalized Jacobian.

\subsubsection{Spectral factorization of \texorpdfstring{$D_V^k$}{DV}}

For notational simplicity, assume first that $n\le q$, and take a full singular value decomposition
\[
  V^k
  =
  \bar U^k
  \begin{bmatrix}
    \diag(\sigma^k) & 0
  \end{bmatrix}
  (\bar W^k)^\top,
  \qquad
  \bar W^k=[\bar W_1^k\;\bar W_2^k].
\]
Let
\[
  \mathcal S_k:=\{i:\sigma_i^k>\kappa_N\},
  \qquad
  \mathcal S_k^c:=\{1,\dots,n\}\setminus\mathcal S_k .
\]
For $H\in\mathbb R^{n\times q}$, define
\[
  \widehat H_1:=(\bar U^k)^\top H\bar W_1^k,
  \qquad
  \widehat H_2:=(\bar U^k)^\top H\bar W_2^k .
\]
The spectral active coordinate space is
\[
  \mathcal E_{V,k}
  :=
  \Bigl\{(Y_1,Y_2):
  (Y_1)_{ij}=0\ \text{if }i,j\in\mathcal S_k^c,\ 
  (Y_2)_{i\ell}=0\ \text{if }i\in\mathcal S_k^c
  \Bigr\}.
\]
Its dimension is
\begin{equation}\label{eq:app:nuc:dVk}
  d_k
  :=
  \dim(\mathcal E_{V,k})
  =
  |\mathcal S_k|(n+q-|\mathcal S_k|).
\end{equation}

Let $P_{\mathcal E_{V,k}}$ denote the coordinate projection that keeps the free entries in $\mathcal E_{V,k}$ and sets the remaining entries to zero.
Define the active spectral-coordinate map
\[
  \mathcal C_{V,k}[H]
  :=
  P_{\mathcal E_{V,k}}(\widehat H_1,\widehat H_2).
\]
The corresponding embedding back to the original residual block space is
\[
  \mathcal U_{V,k}[Y_1,Y_2]
  :=
  \bar U^k
  \begin{bmatrix}
    Y_1 & Y_2
  \end{bmatrix}
  (\bar W^k)^\top .
\]
On the active spectral coordinates, define
\[
  \mathcal J_{V,k}[Y_1,Y_2]
  :=
  \Bigl(
    \Omega^{(1),k}\circ S(Y_1)+\Omega^{(2),k}\circ T(Y_1),\,
    \Omega^{(3),k}\circ Y_2
  \Bigr),
\]
where the coefficient arrays $\Omega^{(1),k},\Omega^{(2),k},\Omega^{(3),k}$ are those in Appendix~\ref{app:DB_DV_formulas}.
With the inactive-side generalized Jacobian selection, fully inactive spectral coordinates are annihilated. 
Therefore restricting to
$\mathcal E_{V,k}$ does not change the value of $D_V^k[H]$, and
\begin{equation}\label{eq:app:nuc:DV_factor}
  D_V^k
  =
  \mathcal U_{V,k}\mathcal J_{V,k}\mathcal C_{V,k}.
\end{equation}

Since $\mathcal E_{V,k}$ has dimension $d_k$, fix a reshaping isomorphism
\[
  \mathfrak R_{V,k}:\mathbb R^{d_k}\to\mathcal E_{V,k}
\]
that inserts a vector into the free spectral coordinates.
Define the finite-dimensional factors
\begin{equation}\label{eq:app:nuc:DV_UV}
  U_{V,k}:=\mathcal U_{V,k}\mathcal J_{V,k}\mathfrak R_{V,k},
  \qquad
  V_{V,k}:=\mathfrak R_{V,k}^{-1}\mathcal C_{V,k}.
\end{equation}
Then
\[
  D_V^k=U_{V,k}V_{V,k},
  \qquad
  U_{V,k}:\mathbb R^{d_k}\to\mathbb R^{n\times q},
  \qquad
  V_{V,k}:\mathbb R^{n\times q}\to\mathbb R^{d_k}.
\]
Here $V_{V,k}$ extracts the active spectral coordinates of a direction, while $U_{V,k}$ applies the singular-value-thresholding generalized Jacobian on those coordinates and embeds the result back into the residual block space.

\subsubsection{Auxiliary low-dimensional system}

Let
\[
  \mathcal Y_k:=\mathbb R^{|\mathcal A_k|\times q}\oplus\mathbb R^{d_k}.
\]
Define
\[
  \mathcal U_k:\mathcal Y_k\to\mathbb R^{n\times q},
  \qquad
  \mathcal V_k:\mathbb R^{n\times q}\to\mathcal Y_k
\]
by
\begin{align}
  \mathcal U_k[\Xi,\zeta]
  &:=
  \frac{1}{1+\mu_k}
  MX_{\mathcal A_k}\mathcal C_{\mathcal A_k}^k[\Xi]
  +
  \frac{1}{1+\mu_k}
  \bigl((1+2\mu_k)M-\mu_k I_n\bigr)\bigl(U_{V,k}[\zeta]\bigr),
  \label{eq:app:nuc:Uk}\\
  \mathcal V_k[H]
  &:=
  \bigl(
    X_{\mathcal A_k}^\top\mathcal K_V^k[H],\,
    V_{V,k}[H]
  \bigr).
  \label{eq:app:nuc:Vk}
\end{align}
Combining \eqref{eq:app:common:T} with $D_V^k=U_{V,k}V_{V,k}$ gives
\begin{equation}\label{eq:app:nuc:T_as_low_rank}
  \widetilde{\mathcal T}_k
  =
  \mu_k I+\mathcal U_k\mathcal V_k.
\end{equation}
Thus \eqref{eq:app:common:reduced} is equivalent to
\[
  (\mu_k I+\mathcal U_k\mathcal V_k)\Delta V^k=\widetilde b^k.
\]

At a nonterminated iteration, $\mu_k>0$. Write
\[
  \Delta V^k
  =
  \mu_k^{-1}\widetilde b^k-\mu_k^{-1}\mathcal U_k[s^k],
  \qquad
  s^k\in\mathcal Y_k .
\]
Substitution yields the auxiliary system
\begin{equation}\label{eq:app:nuc:auxiliary}
  \bigl(I_{\mathcal Y_k}+\mu_k^{-1}\mathcal V_k\mathcal U_k\bigr)s^k
  =
  \mathcal V_k\bigl[\mu_k^{-1}\widetilde b^k\bigr].
\end{equation}
Conversely, if $s^k$ solves \eqref{eq:app:nuc:auxiliary}, then
\begin{equation}\label{eq:app:nuc:recover_dV}
  \Delta V^k
  =
  \mu_k^{-1}\widetilde b^k
  -
  \mu_k^{-1}\mathcal U_k[s^k].
\end{equation}
After vectorizing the block variable in
$\mathbb R^{|\mathcal A_k|\times q}$ and identifying the spectral coordinate with $\mathbb R^{d_k}$, the auxiliary system has dimension
\begin{equation}\label{eq:app:nuc:aux_dim}
  \dim(\mathcal Y_k)
  =
  q|\mathcal A_k|+|\mathcal S_k|(n+q-|\mathcal S_k|).
\end{equation}
It is dimensionally advantageous when
\begin{equation}\label{eq:app:nuc:advantage}
  q|\mathcal A_k|+|\mathcal S_k|(n+q-|\mathcal S_k|)<nq.
\end{equation}
However, this dimensional reduction does not necessarily improve conditioning, since the factor $\mu_k^{-1}$ in the auxiliary system can become large when $\mu_k$ is small.
The wall-clock benefit also depends on the cost of applying the spectral coordinate maps and assembling or applying $\mathcal V_k\mathcal U_k$.
Because $\mathcal U_k$ and $\mathcal V_k$ are not adjoint pairs in general, the auxiliary system is generally nonsymmetric, so a dense direct solver or a Krylov method such as GMRES is natural.

Finally, once $\Delta V^k$ is recovered from \eqref{eq:app:nuc:recover_dV}, the eliminated coefficient blocks are obtained from \eqref{eq:app:common:dBA}--\eqref{eq:app:common:dBI}.

\subsubsection{Transpose case}

When $n>q$, apply the preceding spectral-coordinate construction to $(V^k)^\top\in\mathbb R^{q\times n}$ and set
\[
  D_V^k[H]
  :=
  \bigl(\widetilde D_{(V^k)^\top}[H^\top]\bigr)^\top,
  \qquad
  \widetilde D_{(V^k)^\top}\in
  \partial\prox_{\kappa_N\|\cdot\|_*}\bigl((V^k)^\top\bigr).
\]
Since the reduced equation and recovery formulas use $D_V^k$ only as a fixed linear operator on $\mathbb R^{n\times q}$, \eqref{eq:app:common:reduced},
\eqref{eq:app:nuc:auxiliary}, \eqref{eq:app:nuc:recover_dV}, and
\eqref{eq:app:common:dBA}--\eqref{eq:app:common:dBI} remain unchanged.
The transposed construction has the same spectral dimension
\[
  d_k=|\mathcal S_k|(n+q-|\mathcal S_k|),
\]
where $\mathcal S_k$ is the active singular-value index set of $V^k$, and the resulting factors $U_{V,k}$ and $V_{V,k}$ are composed with transposition so that $D_V^k=U_{V,k}V_{V,k}$ acts on $\mathbb R^{n\times q}$.

The auxiliary system above exposes the additional spectral structure available in the nuclear case. 
The numerical experiments in the main text solve the common $nq$-dimensional reduced system by GMRES unless otherwise stated.

%% file: appendix/proof/fast2.tex
\section{Nonsingularity conditions for locally quadratic convergence}
\label{app:fast_local_convergence}

This appendix proves the loss-specific nonsingularity conditions used in
Theorem~\ref{thm:Gstar_nonsingular}.
We first give a common kernel reduction and then specialize it to the Frobenius and nuclear residual losses.
The probabilistic statements below are not used in the deterministic nonsingularity proof. 
They only show that, under standard high-dimensional scaling, the regimes with $D_V^\ast\neq0$ occur with probability tending to one.

Throughout this appendix, let
\[
  \mathcal A^\ast:=\{j:\|B^\ast_{j:}\|_2>\lambda\},
  \qquad
  \mathcal I^\ast:=\{1,\ldots,p\}\setminus\mathcal A^\ast,
\]
and
\[
  \operatorname{Range}(X_{\mathcal A^\ast})
  :=
  \{X_{\mathcal A^\ast}H:\ H\in\mathbb R^{|\mathcal A^\ast|\times q}\}.
\]
Let
\[
  J^\ast(H_B,H_V)=\bigl(D_B^\ast[H_B],D_V^\ast[H_V]\bigr),
  \qquad
  G^\ast=(I_{\mathcal H}-2\mathcal P)J^\ast+\mathcal P,
\]
where $D_B^\ast$ and $D_V^\ast$ are the generalized Jacobian elements induced by the limiting active structures of $\prox_{\lambda\|\cdot\|_{2,1}}$ and $\prox_\rho$.

\subsection{A common kernel reduction}

\begin{lemma}\label{lem:active_row_basic}
On each active row $j\in\mathcal A^\ast$, the rowwise derivative $D_j^\ast$ of the block soft-thresholding map has eigenvalues
\[
  1,
  \qquad
  1-\frac{\lambda}{\|B^\ast_{j:}\|_2}.
\]
Consequently, $D_{B,\mathcal A^\ast}^\ast$ is invertible and
\[
  \mathcal Q_{\mathcal A^\ast}^\ast
  :=
  (D_{B,\mathcal A^\ast}^\ast)^{-1}-I
  \succeq0 .
\]
\end{lemma}

\begin{proof}
For an active row, write
\[
  u_j^\ast:=\frac{B^\ast_{j:}}{\|B^\ast_{j:}\|_2}.
\]
The derivative of the rowwise block soft-thresholding map is
\[
  D_j^\ast
  =
  \left(1-\frac{\lambda}{\|B^\ast_{j:}\|_2}\right)I_q
  +
  \frac{\lambda}{\|B^\ast_{j:}\|_2}(u_j^\ast)^\top u_j^\ast .
\]
Thus the eigenvalue in the direction $u_j^\ast$ is $1$, and the eigenvalue on the orthogonal complement is $1-\lambda/\|B^\ast_{j:}\|_2\in(0,1)$. 
The stated invertibility and positive semidefiniteness follow row by row.
\end{proof}

\begin{remark}[Restricted injectivity]
The full column rank assumption in
Theorem~\ref{thm:Gstar_nonsingular} can be relaxed to the following restricted injectivity condition
\begin{equation}\label{eq:restricted_injectivity}
\ker(H\mapsto X_{\mathcal A^\ast}H)
\cap
\ker(\mathcal Q_{\mathcal A^\ast}^\ast)
=\{0\}.
\end{equation}
The kernel of $\mathcal Q_{\mathcal A^\ast}^\ast$
consists of rowwise directions parallel to
$B^\ast_{j:}$ on the active rows.
Full column rank of $X_{\mathcal A^\ast}$ implies
\eqref{eq:restricted_injectivity}.
\end{remark}

\begin{lemma}\label{lem:common_nonsingularity_reduction}
The operator $G^\ast$ is nonsingular if and only if $J^\ast-\mathcal P$ is nonsingular. 
Moreover, if $d\in\ker(J^\ast-\mathcal P)$, then for some $H\in\mathbb R^{p\times q}$ and $U\in\mathbb R^{n\times q}$,
\[
  d=(H+X^\top U,\,-XH+U),
\]
and
\[
  D_B^\ast[H+X^\top U]=H,
  \qquad
  D_V^\ast[-XH+U]=-XH.
\]
\end{lemma}

\begin{proof}
Let $R:=I_{\mathcal H}-2\mathcal P$. Since $R^2=I_{\mathcal H}$, we have
\[
  RG^\ast=J^\ast-\mathcal P .
\]
Thus $G^\ast$ is nonsingular if and only if $J^\ast-\mathcal P$ is nonsingular.

For the second claim, decompose any $d\in\mathcal H$ as
\[
  d=(H,-XH)+(X^\top U,U),
\]
where the first term lies in the tangent space of the linear constraint and the second in its orthogonal complement. 
The equation $(J^\ast-\mathcal P)d=0$ is exactly the displayed pair of block equations.
\end{proof}

\subsection{Multitask square-root Lasso (Frobenius norm loss)}

Set
\[
  \kappa_F:=\frac{1}{\sqrt{nq}}.
\]
The Frobenius residual block has two regimes
\[
  \text{Regime 1: }\|V^\ast\|_F<\kappa_F,
  \qquad
  \text{Regime 2: }\|V^\ast\|_F>\kappa_F.
\]
Under the threshold nondegeneracy condition in \eqref{ass:fast_local_nondeg}, these regimes are locally stable. Thus, in a
neighborhood of $Z^\ast$, the row active set and the residual regime remain
fixed, and the generalized Jacobian selection used in the algorithm varies
continuously with $Z$.

In Regime~1, the inactive-side selection gives $D_V^\ast=0$. In Regime~2,
\[
  D_V^\ast[H]
  =
  \left(1-\frac{\kappa_F}{\|V^\ast\|_F}\right)H
  +
  \frac{\kappa_F\langle V^\ast,H\rangle_F}{\|V^\ast\|_F^3}V^\ast .
\]
Hence $D_V^\ast$ has eigenvalue $1$ along $\operatorname{span}\{V^\ast\}$ and
eigenvalue $1-\kappa_F/\|V^\ast\|_F\in(0,1)$ on its orthogonal complement.
Therefore $D_V^\ast$ is self-adjoint and invertible, and in particular
$D_V^\ast\neq0$. Moreover, with
\[
  \mathcal M^\ast:=I-(D_V^\ast)^{-1},
\]
we have
\[
  \mathcal M^\ast\preceq0,
  \qquad
  \ker(\mathcal M^\ast)=\operatorname{span}\{V^\ast\}.
\]

The next result is not used in the deterministic nonsingularity proof.
It only justifies that Regime~2, and hence $D_V^\ast\neq0$,
is typical under standard high-dimensional scaling.

\begin{proposition}\label{prop:frob_regime2_whp}
Consider the model
\[
  Y=XB_0+\sigma E,
\]
where the entries of $E$ are i.i.d. with mean zero and variance one.
Let $\widehat B$ be the multitask square-root Lasso estimator and define its fitted residual block by
\[
  \widehat V:=Y-X\widehat B
  =
  \sigma E-X(\widehat B-B_0).
\]
Assume that $nq\to\infty$, $\sigma\ge\sigma_0>0$, and
\[
  \|X(\widehat B-B_0)\|_F=o_{\mathbb P}(\sigma\sqrt{nq}).
\]
Then
\[
  \|\widehat V\|_F
  =
  \sigma\sqrt{nq}\bigl(1+o_{\mathbb P}(1)\bigr),
\]
and consequently
\[
  \mathbb P\bigl(\|\widehat V\|_F>\kappa_F\bigr)\to1.
\]
For a corresponding DRS fixed point,
$\widehat V=\prox_\rho(V^\ast)$.
Thus $\widehat V\ne0$ implies
$\|V^\ast\|_F>\kappa_F$, so Regime~2
occurs with probability tending to one.
\end{proposition}

\begin{proof}
By the reverse triangle inequality,
\[
  \bigl|\|\widehat V\|_F-\sigma\|E\|_F\bigr|
  \le
  \|X(\widehat B-B_0)\|_F .
\]
Since the entries of $E$ have mean zero and variance one,
\[
  \frac{\|E\|_F}{\sqrt{nq}}\xrightarrow{\mathbb P}1 .
\]
Together with the assumed prediction-consistency, this gives
\[
  \|\widehat V\|_F
  =
  \sigma\|E\|_F
  +
  o_{\mathbb P}(\sigma\sqrt{nq})
  =
  \sigma\sqrt{nq}\bigl(1+o_{\mathbb P}(1)\bigr).
\]
Since $\kappa_F=1/\sqrt{nq}$ and $\sigma\ge\sigma_0>0$,
\[
  \frac{\|\widehat V\|_F}{\kappa_F}
  =
  \sigma nq\bigl(1+o_{\mathbb P}(1)\bigr)
  \xrightarrow{\mathbb P}\infty .
\]
Therefore,
\[
  \mathbb P\bigl(\|\widehat V\|_F>\kappa_F\bigr)\to1.
\]
\end{proof}

\begin{remark}[On the prediction-consistency assumption]
\label{rem:multitask}
Let
\[
  \Delta:=\widehat B-B_0,
  \qquad
  S_0:=\{j:B_{0,j:}\ne0\},
  \qquad
  s:=|S_0|.
\]
The prediction-consistency condition
\[
  \|X\Delta\|_F=o_{\mathbb P}(\sigma\sqrt{nq})
\]
is implied by the multitask square-root Lasso theory of \citep{massias2020support} under standard sparse high-dimensional assumptions.

Indeed, consider
\[
  Y=XB_0+\sigma E,
  \qquad
  E_{ij}\overset{\mathrm{i.i.d.}}{\sim}N(0,1),
\]
and let $\Psi=X^\top X/n$. Under the mutual-incoherence condition on $\Psi$, the
size condition
\[
  \lambda\|B_0\|_{2,1}\le \eta\sigma,
\]
and the theoretical choice
\[
  \lambda
  =
  \frac{2\sqrt2}{\sqrt{nq}}
  \left(1+A\sqrt{\frac{\log p}{q}}\right),
  \qquad A>\sqrt2,
\]
the proof of \citep[Proposition~8]{massias2020support} gives, with high probability,
\[
  \frac{1}{q}
  \|\Psi\Delta\|_{2,\infty}
  =
  O_{\mathbb P}(\lambda\sigma).
\]
Moreover, the cone condition and the $\ell_{2,\infty}$ comparison in \citep[Lemma~4]{massias2020support} give
\[
  \|\Delta\|_{2,\infty}
  =
  O_{\mathbb P}(\|\Psi\Delta\|_{2,\infty}).
\]
Hence
\[
  \|\Delta\|_{2,1}
  \le
  4\|\Delta_{S_0}\|_{2,1}
  \le
  4s\|\Delta\|_{2,\infty}
  =
  O_{\mathbb P}\left(s\|\Psi\Delta\|_{2,\infty}\right).
\]
Using the duality between $\|\cdot\|_{2,1}$ and $\|\cdot\|_{2,\infty}$,
\[
  \frac{1}{n}\|X\Delta\|_F^2
  =
  \langle \Delta,\Psi\Delta\rangle
  \le
  \|\Delta\|_{2,1}\|\Psi\Delta\|_{2,\infty}
  =
  O_{\mathbb P}(s q^2\lambda^2\sigma^2).
\]
Substituting the above value of $\lambda$ yields
\[
  \frac{1}{\sqrt{nq}}\|X\Delta\|_F
  =
  O_{\mathbb P}\!\left(
    \sigma\sqrt{\frac{s}{n}}
    \left(1+\sqrt{\frac{\log p}{q}}\right)
  \right).
\]
Therefore,
\[
  \|X\Delta\|_F=o_{\mathbb P}(\sigma\sqrt{nq})
\]
whenever
\[
  \frac{s}{n}\to0,
  \qquad
  \frac{s\log p}{nq}\to0.
\]
Thus the prediction-consistency condition used in Proposition~\ref{prop:frob_regime2_whp} follows under the usual sparse high-dimensional scaling for the multitask square-root Lasso.
\end{remark}

\begin{lemma}\label{lem:frob_regime2_nonsingular}
Suppose that the Frobenius residual block is in Regime~2, equivalently
$\|V^\ast\|_F>\kappa_F$. If
\begin{enumerate}
  \item the restricted injectivity condition \eqref{eq:restricted_injectivity} holds,
  \item $\operatorname{span}\{V^\ast\}\cap
  \operatorname{Range}(X_{\mathcal A^\ast})=\{0\}$,
\end{enumerate}
then $G^\ast$ is nonsingular.
\end{lemma}

\begin{proof}
By Lemma~\ref{lem:common_nonsingularity_reduction}, it suffices to prove $\ker(J^\ast-\mathcal P)=\{0\}$.
Let $d\in\ker(J^\ast-\mathcal P)$, and let $H,U$ be as in Lemma~\ref{lem:common_nonsingularity_reduction}.

The inactive rows give $H_{\mathcal I^\ast}=0$. 
On the active rows,
\[
  X_{\mathcal A^\ast}^\top U
  =
  \mathcal Q_{\mathcal A^\ast}^\ast[H_{\mathcal A^\ast}],
  \qquad
  \mathcal Q_{\mathcal A^\ast}^\ast
  =
  (D_{B,\mathcal A^\ast}^\ast)^{-1}-I\succeq0.
\]
Set
\[
  W:=X_{\mathcal A^\ast}H_{\mathcal A^\ast}.
\]
The residual equation gives
\[
  U=\mathcal M^\ast[W].
\]
Taking the Frobenius inner product of the active-row equation with $H_{\mathcal A^\ast}$ yields
\[
  \langle W,\mathcal M^\ast[W]\rangle_F
  =
  \langle H_{\mathcal A^\ast},
  \mathcal Q_{\mathcal A^\ast}^\ast[H_{\mathcal A^\ast}]\rangle_F.
\]
The left-hand side is nonpositive and the right-hand side is nonnegative, so both are zero. 
Hence
\[
  W\in\ker(\mathcal M^\ast)=\operatorname{span}\{V^\ast\}.
\]
Since also $W\in\operatorname{Range}(X_{\mathcal A^\ast})$, the intersection condition gives $W=0$. 
Since $\mathcal Q_{\mathcal A^\ast}^\ast\succeq0$ and
$\langle H_{\mathcal A^\ast},
\mathcal Q_{\mathcal A^\ast}^\ast[H_{\mathcal A^\ast}]
\rangle_F=0$, we have
$H_{\mathcal A^\ast}\in\ker(\mathcal Q_{\mathcal A^\ast}^\ast)$.
Together with $X_{\mathcal A^\ast}H_{\mathcal A^\ast}=W=0$,
\eqref{eq:restricted_injectivity} yields
$H_{\mathcal A^\ast}=0$, hence $H=0$.

Then the residual equation gives $U=0$, so $d=0$. Therefore $G^\ast$ is nonsingular.
\end{proof}

\subsection{Multivariate square-root Lasso (nuclear norm loss)}
\label{app:fast_local_convergence:nuclear}

Set
\[
  \kappa_N:=\frac{1}{\sqrt{nq(n\wedge q)}},
  \qquad
  m:=n\wedge q.
\]
Let
\[
  \sigma_1(V^\ast)\ge\cdots\ge\sigma_m(V^\ast)\ge0
\]
be the singular values of $V^\ast$, and define the spectral active set
\[
  \mathcal S^\ast
  :=
  \{i:\sigma_i(V^\ast)>\kappa_N\}.
\]
The nuclear residual block has two regimes
\[
  \text{Regime 1 (spectrally inactive): }\mathcal S^\ast=\varnothing,
  \qquad
  \text{Regime 2 (spectrally active): }\mathcal S^\ast\ne\varnothing.
\]
Equivalently, under the inactive-side generalized Jacobian selection,
\[
  \mathcal S^\ast=\varnothing
  \quad\Longleftrightarrow\quad
  D_V^\ast=0,
  \qquad
  \mathcal S^\ast\ne\varnothing
  \quad\Longleftrightarrow\quad
  D_V^\ast\ne0.
\]
The threshold nondegeneracy condition in \eqref{ass:fast_local_nondeg} implies
that the row active set and the spectral active set are locally stable.

For the active case, let $\mathcal E_{V,\ast}$ be the active spectral coordinate
space and let $\widehat{\mathcal E}_{V,\ast}$ be its embedding into
$\mathbb R^{n\times q}$, as constructed in
Appendix~\ref{app:structured_newton_nuclear}. Under the inactive-side selection
used in defining $D_V^\ast$, all fully inactive spectral coordinates are
annihilated. On the active spectral coordinates,
\[
  D_V^\ast
  =
  \mathcal U_{V,\ast}\mathcal J_{V,\ast}\mathcal C_{V,\ast},
\]
where $\mathcal C_{V,\ast}$ extracts the active spectral coordinates,
$\mathcal J_{V,\ast}$ is the divided-difference operator associated with
singular-value thresholding, and $\mathcal U_{V,\ast}$ embeds the result back
into $\mathbb R^{n\times q}$. Under threshold nondegeneracy, the coefficients
of $\mathcal J_{V,\ast}$ are positive on the active spectral coordinate space
and bounded above by one. Hence $\mathcal J_{V,\ast}$ is self-adjoint and
invertible on $\mathcal E_{V,\ast}$. Therefore
\[
  \operatorname{Range}(D_V^\ast)=\widehat{\mathcal E}_{V,\ast},
  \qquad
  \ker(D_V^\ast)=\widehat{\mathcal E}_{V,\ast}^{\perp}.
\]

Define
\begin{equation}\label{eq:resid_act_dir}
  \mathcal M_V^\ast
  :=
  I_{\widehat{\mathcal E}_{V,\ast}}
  -
  \bigl(D_V^\ast|_{\widehat{\mathcal E}_{V,\ast}}\bigr)^{-1},
  \qquad
  \mathcal N_V^\ast:=\ker(\mathcal M_V^\ast).
\end{equation}

Since the eigenvalues of
$D_V^\ast|_{\widehat{\mathcal E}_{V,\ast}}$ lie in $(0,1]$, the operator
$\mathcal M_V^\ast$ is negative semidefinite on
$\widehat{\mathcal E}_{V,\ast}$.

The next result is again only a typicality statement. The deterministic
nonsingularity proof below assumes the spectrally active condition directly.

\begin{proposition}\label{prop:nuc_active_whp}
Consider the model
\[
  Y=XB_0+\sigma E,
\]
where the entries of $E$ are i.i.d. with mean zero and variance one.
Let $\widehat B$ be the multivariate square-root Lasso estimator and define its fitted residual block by
\[
  \widehat V:=Y-X\widehat B
  =
  \sigma E-X(\widehat B-B_0).
\]
Let
\[
  \widehat{\mathcal S}
  :=
  \{i:\sigma_i(\widehat V)>\kappa_N\},
  \qquad
  \kappa_N=\frac{1}{\sqrt{nq(n\wedge q)}} .
\]
Assume that $nq\to\infty$, $\sigma\ge\sigma_0>0$, and
\[
  \|X(\widehat B-B_0)\|_F=o_{\mathbb P}(\sigma\sqrt{nq}).
\]
Then
\[
  \mathbb P(\widehat{\mathcal S}\ne\varnothing)\to1.
\]
For a corresponding DRS fixed point,
$\widehat V=\prox_\rho(V^\ast)$.
Thus $\widehat V\ne0$ implies
$\mathcal S^\ast\ne\varnothing$, so the
spectrally active regime occurs with probability
tending to one.
\end{proposition}

\begin{proof}
By the reverse triangle inequality,
\[
  \bigl|\|\widehat V\|_F-\sigma\|E\|_F\bigr|
  \le
  \|X(\widehat B-B_0)\|_F .
\]
Since the entries of $E$ have mean zero and variance one,
\[
  \frac{\|E\|_F}{\sqrt{nq}}\xrightarrow{\mathbb P}1 .
\]
Together with the assumed prediction-consistency, this gives
\[
  \|\widehat V\|_F
  =
  \sigma\sqrt{nq}\bigl(1+o_{\mathbb P}(1)\bigr).
\]
Hence, since $\sigma\ge\sigma_0>0$,
\[
  \mathbb P\left(\|\widehat V\|_F>\frac{1}{\sqrt{nq}}\right)\to1.
\]

It remains to relate this Frobenius norm event to the spectral active set. Let $m:=n\wedge q$. If $\widehat{\mathcal S}=\varnothing$, then every singular value of $\widehat V$ is at most $\kappa_N$. Therefore
\[
  \|\widehat V\|_F^2
  =
  \sum_{i=1}^{m}\sigma_i(\widehat V)^2
  \le
  m\kappa_N^2
  =
  \frac{1}{nq}.
\]
Thus
\[
  \|\widehat V\|_F>\frac{1}{\sqrt{nq}}
  \quad\Longrightarrow\quad
  \widehat{\mathcal S}\ne\varnothing .
\]
Combining this implication with the high-probability Frobenius norm event gives
\[
  \mathbb P(\widehat{\mathcal S}\ne\varnothing)\to1.
\]
\end{proof}

\begin{remark}[On the prediction-consistency assumption]
\label{rem:multivariate}
Let
\[
  \Delta:=\widehat B-B_0,
  \qquad
  \widehat E:=Y-X\widehat B,
  \qquad
  S_0:=\{j:B_{0,j:}\ne0\},
  \qquad
  s:=|S_0|.
\]
The prediction-consistency condition
\[
  \|X\Delta\|_F=o_{\mathbb P}(\sigma\sqrt{nq})
\]
also follows from the multivariate square-root
Lasso theory of \citep{massias2020support}.

Specifically, assume that the entries of $E$ are i.i.d.
$N(0,1)$, let $\Psi=X^\top X/n$, and assume the
mutual-incoherence condition on $\Psi$. In addition, assume the multivariate square-root Lasso regularity
condition that $\widehat E\widehat E^\top$ is invertible and that there exists
$\eta>0$ such that
\[
  \left\|
  \left(\frac{1}{q}\widehat E\widehat E^\top\right)^{1/2}
  \right\|_2
  \le
  (2+\eta)\sigma .
\]

Under these conditions, consider the theoretical choice
\[
  \lambda
  =
  \frac{2\sqrt{2}}{\sqrt{nq}}
  \left(1+A\sqrt{\frac{\log p}{q}}\right),
  \qquad A>\sqrt{2},
\]
and further assume that
\[
  p^{1-A^2/2}+2n\exp(-cq/n)\to0,
\]
where $c>0$ is the constant in
\citep[Proposition~12]{massias2020support}.

The argument in its proof then yields
\[
  \frac{1}{q}\|\Psi\Delta\|_{2,\infty}
  =
  O_{\mathbb P}(\lambda\sigma).
\]
Moreover, the cone condition and the $\ell_{2,\infty}$ comparison in \citep[Lemma~4]{massias2020support} imply
\[
  \|\Delta\|_{2,1}
  \le
  4\|\Delta_{S_0}\|_{2,1}
  \le
  4s\|\Delta\|_{2,\infty}
  =
  O_{\mathbb P}\!\left(s\|\Psi\Delta\|_{2,\infty}\right).
\]
Therefore, by the duality between $\|\cdot\|_{2,1}$ and
$\|\cdot\|_{2,\infty}$,
\[
  \frac{1}{n}\|X\Delta\|_F^2
  =
  \langle \Delta,\Psi\Delta\rangle
  \le
  \|\Delta\|_{2,1}\|\Psi\Delta\|_{2,\infty}
  =
  O_{\mathbb P}\!\left(sq^2\lambda^2\sigma^2\right).
\]
Substituting the value of $\lambda$ yields
\[
  \frac{1}{\sqrt{nq}}\|X\Delta\|_F
  =
  O_{\mathbb P}\!\left(
    \sigma\sqrt{\frac{s}{n}}
    \left(1+\sqrt{\frac{\log p}{q}}\right)
  \right).
\]
Consequently,
\[
  \|X(\widehat B-B_0)\|_F=o_{\mathbb P}(\sigma\sqrt{nq})
\]
whenever
\[
  \frac{s}{n}\to0,
  \qquad
  \frac{s\log p}{nq}\to0.
\]
Thus, under these assumptions and the above sparse
high-dimensional scaling, the prediction-consistency
condition in Proposition~\ref{prop:nuc_active_whp} holds.
\end{remark}

\begin{lemma}\label{lem:nuclear_active_nonsingular}
Suppose that the nuclear residual block is in Regime~2, equivalently
$\mathcal S^\ast\ne\varnothing$ or $D_V^\ast\ne0$. If
\begin{enumerate}
  \item the restricted injectivity condition \eqref{eq:restricted_injectivity} holds,
  \item $\mathcal N_V^\ast\cap\operatorname{Range}(X_{\mathcal A^\ast})=\{0\}$,
  \item $\ker(D_V^\ast)\cap\ker(X_{\mathcal A^\ast}^\top)=\{0\}$,
\end{enumerate}
then $G^\ast$ is nonsingular.
\end{lemma}

\begin{proof}
By Lemma~\ref{lem:common_nonsingularity_reduction}, it suffices to prove $\ker(J^\ast-\mathcal P)=\{0\}$.
Let $d\in\ker(J^\ast-\mathcal P)$, and let $H,U$ be as in Lemma~\ref{lem:common_nonsingularity_reduction}.

The inactive rows give $H_{\mathcal I^\ast}=0$. Set
\[
  W:=X_{\mathcal A^\ast}H_{\mathcal A^\ast}.
\]
The active rows give
\[
  X_{\mathcal A^\ast}^\top U
  =
  \mathcal Q_{\mathcal A^\ast}^\ast[H_{\mathcal A^\ast}],
  \qquad
  \mathcal Q_{\mathcal A^\ast}^\ast
  =
  (D_{B,\mathcal A^\ast}^\ast)^{-1}-I\succeq0.
\]
The residual equation implies
\[
  W\in\operatorname{Range}(D_V^\ast)=\widehat{\mathcal E}_{V,\ast}.
\]
Thus we can write
\[
  U=\mathcal M_V^\ast[W]+U_0,
  \qquad
  U_0\in\ker(D_V^\ast).
\]
Taking the Frobenius inner product of the active-row equation with $H_{\mathcal A^\ast}$ gives
\[
  \langle W,\mathcal M_V^\ast[W]\rangle_F
  +
  \langle W,U_0\rangle_F
  =
  \langle H_{\mathcal A^\ast},
  \mathcal Q_{\mathcal A^\ast}^\ast[H_{\mathcal A^\ast}]\rangle_F.
\]
Since $W\in\widehat{\mathcal E}_{V,\ast}$ and $U_0\in\ker(D_V^\ast)=\widehat{\mathcal E}_{V,\ast}^{\perp}$, we have
$\langle W,U_0\rangle_F=0$. Moreover, $\mathcal M_V^\ast\preceq0$, while $\mathcal Q_{\mathcal A^\ast}^\ast\succeq0$. 
Hence both sides vanish and
\[
  W\in\ker(\mathcal M_V^\ast)=\mathcal N_V^\ast.
\]
Because also $W\in\operatorname{Range}(X_{\mathcal A^\ast})$, the second assumption gives $W=0$. 
Since $\mathcal Q_{\mathcal A^\ast}^\ast\succeq0$ and
$\langle H_{\mathcal A^\ast},
\mathcal Q_{\mathcal A^\ast}^\ast[H_{\mathcal A^\ast}]
\rangle_F=0$, we have
$H_{\mathcal A^\ast}\in\ker(\mathcal Q_{\mathcal A^\ast}^\ast)$.
Together with $X_{\mathcal A^\ast}H_{\mathcal A^\ast}=W=0$,
\eqref{eq:restricted_injectivity} yields
$H_{\mathcal A^\ast}=0$, hence $H=0$.
The active-row equation then gives
\[
  X_{\mathcal A^\ast}^\top U_0=0.
\]
Since $U_0\in\ker(D_V^\ast)$, the third assumption gives $U_0=0$. Thus $d=0$, and $G^\ast$ is nonsingular.
\end{proof}

Combining Lemmas~\ref{lem:frob_regime2_nonsingular} and
\ref{lem:nuclear_active_nonsingular} proves
Theorem~\ref{thm:Gstar_nonsingular} and its extension
under \eqref{eq:restricted_injectivity}.

The probabilistic propositions show that the regimes
with $D_V^\ast\neq0$ occur with probability tending
to one under the stated prediction-consistency assumptions.

%% file: appendix/Experiment/metrics_implement.tex
\section{Evaluation metrics and implementation details}
\label{app:evaluation_metrics}

This appendix summarizes the metrics, stopping rules, and implementation details used in the experiments.
For a fixed residual loss $\rho$, we write
\[
  f(B)
  :=
  \rho(Y-XB)+\lambda\|B\|_{2,1}.
\]
In the Frobenius and nuclear cases,
\[
  \rho_F(V)=\frac{1}{\sqrt{nq}}\|V\|_F,
  \qquad
  \rho_N(V)=\frac{1}{\sqrt{nq(n\wedge q)}}\|V\|_* .
\]
In the univariate case $q=1$, the same notation is used with $B$ identified with $\beta$.
For each problem instance, $B^{\mathrm{ref}}$ denotes
the candidate solution attaining the smallest objective
value, as described in Appendix E.3.
In the simulation studies, $B_0$ denotes the true coefficient matrix.
For real-data experiments, $B_0$ is unavailable, so we evaluate prediction accuracy, objective value, and runtime.

\subsection{Summary metrics}
\label{app:summary_metrics}

Table~\ref{tab:final_solution_metrics} lists the final-solution metrics.
The matrix formulas reduce to the corresponding vector formulas in the univariate case.
For support recovery, let $S_0$ denote the true active row set and let $S^\ast_t$ denote the set of selected rows obtained from the nonzero estimated rows or, when needed, from the top $t$ row norms.

\begin{table}[ht]
\centering
\caption{Final-solution metrics used in the experiments.}
\label{tab:final_solution_metrics}
\footnotesize
\begin{tabular}{lll}
\toprule
Metric & Definition & Used in \\
\midrule
Relative coefficient error
&
$\displaystyle
\frac{\|B^\ast-B_0\|_F}{\max\{\|B_0\|_F,10^{-15}\}}
$
&
Synthetic experiments \\[2mm]

Relative measurement error
&
$\displaystyle
\frac{\|Y-XB^\ast\|_F}{\max\{\|Y\|_F,10^{-15}\}}
$
&
Synthetic experiments \\[2mm]

Weighted prediction error (WPE)
&
$\displaystyle
\frac{\|(Y_{\rm test}-X_{\rm test}B^\ast)D_q^{-1}\|_F^2}{n_{\rm test}q}
$
&
Real-data experiments \\[2mm]

Frobenius prediction error (FPE)
&
$\displaystyle
\frac{\|Y_{\rm test}-X_{\rm test}B^\ast\|_F}{1000}
$
&
Real-data Frobenius norm loss \\[2mm]

Nuclear prediction error (NPE)
&
$\displaystyle
\frac{\|Y_{\rm test}-X_{\rm test}B^\ast\|_*}{1000}
$
&
Real-data nuclear norm loss \\[2mm]

Support failure ratio
&
$\displaystyle
1-\frac{|S^\ast_t\cap S_0|}{|S_0|}
$
&
Simulation experiments \\[2mm]

Effective sparsity
&
$\displaystyle
\frac{\|B^\ast\|_{2,1}^2}{\|B^\ast\|_F^2}
$
&
Simulation experiments \\
\bottomrule
\end{tabular}
\end{table}

In the multivariate real-data experiments, $D_q$ denotes the diagonal matrix of the complete data response standard deviations.
For the univariate experiments, the effective sparsity reduces to $\|\beta^\ast\|_1^2/\|\beta^\ast\|_2^2$.

\subsection{Iteration-wise metrics}
\label{app:trace_metrics}

Table~\ref{tab:iteration_metrics} lists the metrics used in the optimization traces.
All gaps are computed relative to the common reference
solution $B^{\mathrm{ref}}$ defined in Appendix E.3.
\begin{table}[ht]
\centering
\caption{Iteration-wise metrics used in the optimization traces.}
\label{tab:iteration_metrics}
\small
\begin{tabular}{lll}
\toprule
Metric & Definition & Used in \\
\midrule

DRS residual norm
&
$\displaystyle
\|F(Z^k)\|_{\mathcal H}
$
&
RSSN traces \\[2mm]

Relative objective gap
&
$\displaystyle
\frac{\bigl[f(B^k)-f(B^{\rm ref})\bigr]_+}{\max\{|f(B^{\rm ref})|,1\}}
$
&
All trace benchmarks \\[2mm]

Relative coefficient gap
&
$\displaystyle
\frac{\|B^k-B^{\rm ref}\|_F}{\max\{\|B^{\rm ref}\|_F,1\}}
$
&
All trace benchmarks \\
\bottomrule
\end{tabular}
\end{table}

The DRS residual norm is reported only for RSSN, since it is the fixed-point residual associated with the RSSN formulation.
For baseline methods, the trace plots report
objective and coefficient gaps relative to
the same reference solution $B^{\mathrm{ref}}$.

\subsection{Reference solutions and stopping rules}
\label{app:stopping_rules}

All comparisons use the reference-solution protocol described in the main text.
For each problem instance, we compute a
high-accuracy RSSN candidate solution using the same data
and regularization parameter. The RSSN candidate is obtained
by reducing the DRS residual norm $\|F(Z^k)\|_{\mathcal H}$
below a prescribed tolerance, set to $10^{-9}$ for the
synthetic experiments and $10^{-8}$ for the remaining
experiments. We then define $B^{\mathrm{ref}}$ as the
candidate solution attaining the smallest objective value
among the solutions obtained for that instance.

Competing methods are evaluated by the relative objective gap
\[
  \operatorname{gap}(B)
  :=
  \frac{\bigl[f(B)-f(B^{\rm ref})\bigr]_+}
       {\max\{|f(B^{\rm ref})|,1\}} .
\]
Unless otherwise stated, a benchmark run is terminated when this gap reaches the target tolerance or when the time limit is reached.
If the time limit is reached first, the final available iterate is reported.
For both multivariate synthetic and real-data benchmarks, the objective-gap tolerance is $10^{-8}$, with time limits of $60$ and $300$ seconds, respectively.
The univariate experiments follow the original benchmark design, with the additional relative-step stopping rule $\|\beta^{k+1}-\beta^k\|_2/\|\beta^k\|_2\le 10^{-5}$ and a $60$-second time limit.
Solver time denotes the optimization time after the data and regularization parameter have been fixed.
It excludes data generation, preprocessing, cross-validation, and computation of the reference solution.

\subsection{Real-data preprocessing and tuning}
\label{app:real_preprocessing}

Real-data experiments use the LIHC dataset with both DNA methylation and mRNA expression measurements.
DNA methylation variables are used as predictors and mRNA expression levels as responses.
The features are ranked by median absolute deviation, and the top $p$ methylation variables and the top $q$ mRNA variables are selected for each configuration.
The samples are split into training and test sets of sizes $250$ and $117$ across 30 independent replications.

For each loss, we compute a loss-specific $\lambda_{\max}$ as the upper end of the regularization path, chosen so that the zero coefficient matrix satisfies the corresponding optimality condition.
We then form a geometric grid from $\lambda_{\max}$ down to
$0.1\lambda_{\max}$.
The tuning parameter is selected by five-fold cross-validation, using squared prediction error averaged over all responses.
The selected $\lambda$ is then fixed for both RSSN and the corresponding baseline in the final benchmark.

\subsection{Implementation details}
\label{app:implementation_details}
The multitask and multivariate square-root Lasso experiments
are implemented in PyTorch 2.4.0 using double precision,
while the univariate experiments are conducted in MATLAB Online.
For the multitask and multivariate square-root Lasso experiments,
matrix operations are run on an NVIDIA TITAN V GPU with CUDA 12.1.
The reduced Newton systems in RSSN are solved by GMRES in matrix-free form.
The coefficient direction is then recovered using the formulas in Appendix~\ref{app:common_active_reduction}.
The GMRES solve is terminated once the recovered full direction satisfies the inexact Newton residual condition \eqref{eq:inexact_newton_residual}.

\begin{table}[ht]
\centering
\caption{Main RSSN safeguard and regularization parameters used in the experiments.}
\label{tab:rssn_main_parameters}
\small
\begin{tabular}{lll}
\toprule
Category & Parameter & Value \\
\midrule
Safeguard
& $\nu$
& $0.999999$ \\

Safeguard
& $\eta_1,\eta_2$
& $5\times 10^{-3},\,0.1$ \\

Safeguard
& $\beta$
& $1.9999$ \\

Line search
& $\delta$
& $0.4$ \\

Line search
& maximum backtracking steps
& $10$ \\

Regularization
& $\gamma_1,\gamma_2$
& $1.1,\,1.2$ \\

Regularization
& $\theta_0$
& $10^{-2}$ \\

Regularization
& $\theta_{\min}$
& $10^{-3}$ \\
\bottomrule
\end{tabular}
\end{table}

Table~\ref{tab:rssn_main_parameters} lists the main safeguard and regularization parameters used by RSSN.
The same values are used across the Frobenius and nuclear experiments unless otherwise stated.

For the synthetic experiments, the tuning parameter is fixed according to the theoretical choice associated with each simulation design.
For the multitask experiments, we use a scaled version of the theoretical multitask square-root Lasso penalty level of \cite{massias2020support}, namely
\[
\lambda_{\mathrm{F}}
=
0.25\cdot
\frac{2\sqrt{2}}{\sqrt{nq}}
\left(
1+A\sqrt{\frac{\log p}{q}}
\right),
\]
with the constant $A = 1.5$.
For the multivariate experiments, we first compute the principled penalty level from \cite{molstad2022new},
\[
\lambda_{\mathrm{M}}
=
c\sqrt{\frac{4k\log p}{n-2}}
+
c\sqrt{\frac{q}{n}},
\]
with the constant $c=1.1, k=2.1$, and then rescale it to match our normalization,
\[
\lambda_{\mathrm{N}}
=
\frac{\lambda_{\mathrm{M}}}{\sqrt{q\min(n,q)}}.
\]
In each comparison, the baseline method is evaluated on the same training data and with the same tuning parameter as RSSN, using SCL for the Frobenius-loss experiments and MSRL for the nuclear-loss experiments.

For real-data experiments, the tuning parameter is selected by the five-fold cross-validation procedure described above.

%% file: appendix/Experiment/univariate.tex
\section{Additional experiments for the univariate square-root Lasso}
\label{app:univariate_experiments}

This appendix reports additional experiments for the univariate square-root Lasso
\[
  \min_{\beta\in\mathbb R^p}
  \frac{1}{\sqrt n}\|y-X\beta\|_2+\lambda\|\beta\|_1 .
\]
These experiments serve as a $q=1$ validation of the same RSSN framework used in the multivariate experiments.
They also provide a clearer view of the safeguard mechanism, since in the univariate setting we can directly track the transition from safeguard steps to Newton steps.

All comparisons follow the reference-solution protocol used in the main text.
We compare RSSN with three IRLS variants, denoted IRLS(sqrt), IRLS($0.5\sigma$), and IRLS(sqrt+restart), as well as the smoothed concomitant Lasso \citep{ndiaye2017efficient}. 
The latter is included because it was the only non-IRLS method reported to achieve performance comparable to the IRLS variants in the reference study.
The oracle estimator on the true support is included only in the simulation as an unattainable benchmark for statistical accuracy.

\subsection{Simulation}
\label{app:univariate_sim}

We follow the simulation design of \citep[Section~7.2]{verdun2024fast}.
For each trial, we generate a Gaussian design matrix $X\in\mathbb R^{200\times 5000}$ and a sparse coefficient vector $\beta_0\in\mathbb R^{5000}$ with $s=20$ nonzero entries.
The response is generated as $y=X\beta_0+\varepsilon$.
The noise vector is scaled to attain target SNR levels
\[
  {\rm SNR}_{\rm dB}
  =
  20\log_{10}
  \left(
  \frac{\|X\beta_0\|_2}{\|\varepsilon\|_2}
  \right).
\]
We consider SNR levels $10,20,\ldots,60$ dB and repeat each experiment over 30 independent trials.
Each algorithm is terminated when it satisfies the prescribed accuracy criterion or reaches the 60-second time limit. The reported metrics are relative coefficient error, relative measurement error, runtime, support failure ratio, and effective sparsity. The sparsity-related metrics are included here to complement the main text metrics.

\begin{figure}[ht]
\centering
\includegraphics[width=0.95\textwidth]{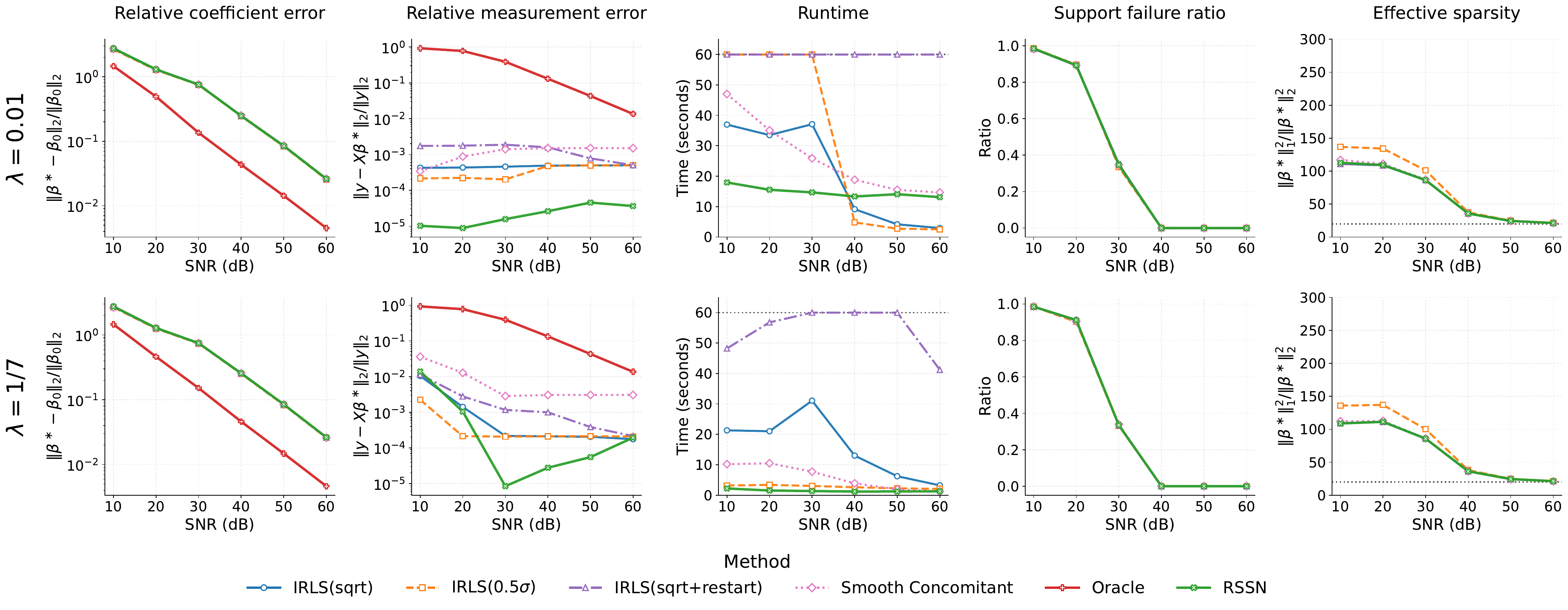}
\caption{
Final-solution metrics for the univariate square-root Lasso simulation.
The two rows correspond to $\lambda=0.01$ and $\lambda=1/7$.
}
\label{fig:univariate_summary}
\end{figure}

Figure~\ref{fig:univariate_summary} summarizes the final-solution metrics for two choices of $\lambda$.
These choices follow the settings used in the IRLS study of \citep[Section~7.2]{verdun2024fast}, where they are tied to the theoretical behavior of the IRLS schemes.
Each point is averaged over 30 independent trials.
Across SNR levels, RSSN achieves statistical accuracy comparable to the best non-oracle methods.
As the SNR increases, the relative coefficient error decreases, the support failure ratio drops, and the effective sparsity moves closer to the true sparsity level.
As expected, the oracle estimator gives the smallest coefficient error because it is fit on the true support.

Among feasible methods, RSSN closely matches the statistical behavior of the IRLS variants and the smoothed concomitant Lasso.
The main difference is computational.
For $\lambda=0.01$, RSSN remains stable across all SNR levels and avoids the timeout behavior observed for some competing methods at low SNR.
For the larger regularization level $\lambda=1/7$, RSSN is consistently among the fastest methods across SNR levels.
Thus, the final-solution results are consistent with the multivariate experiments, as RSSN reaches the same statistical target with lower computational cost.

\begin{figure}[ht]
\centering
\includegraphics[width=0.95\textwidth]{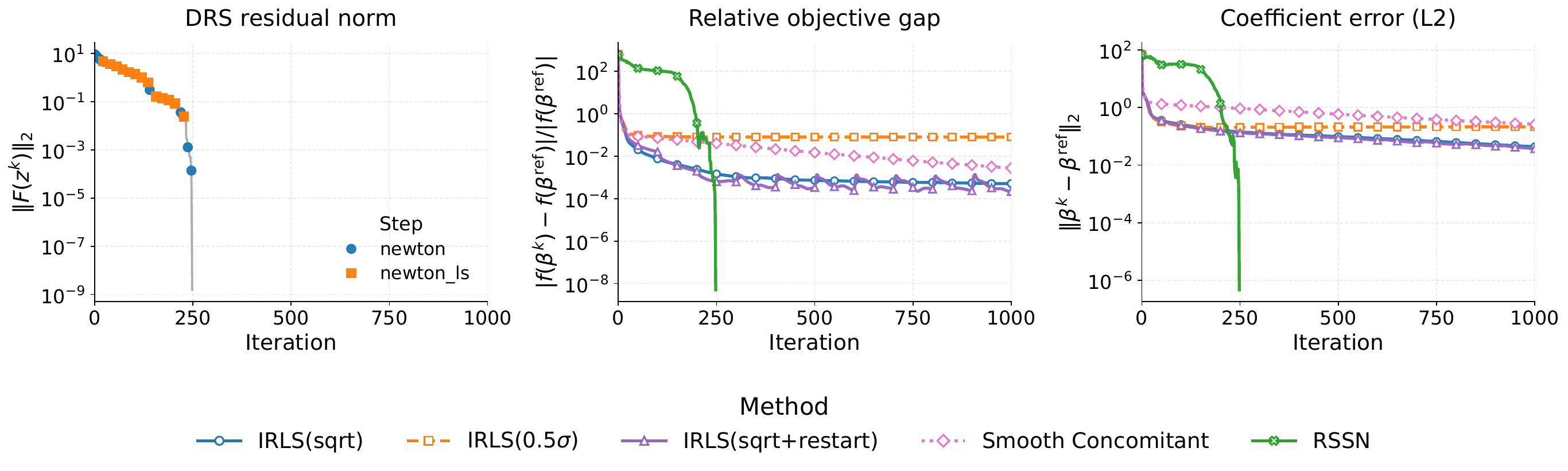}
\caption{
Representative iteration traces for the univariate square-root Lasso simulation.
}
\label{fig:univariate_trace}
\end{figure}

Figure~\ref{fig:univariate_trace} reports representative iteration traces from a single replication for $\lambda = 1/7$.
All methods are compared against the common
reference solution $\beta^{\mathrm{ref}}$.
RSSN rapidly decreases the DRS residual and reaches the reference objective level in far fewer iterations than the competing methods.
The relative objective gap and coefficient errors show the same pattern.

The IRLS variants and the smoothed concomitant Lasso reduce the objective and coefficient errors more gradually, requiring many more iterations to approach the same reference solution.
These traces explain the runtime difference observed in Figure~\ref{fig:univariate_summary}.
The competing methods can reach a similar estimator, but RSSN follows a much shorter high-accuracy optimization path.

The univariate experiment also allows us to examine the safeguard mechanism directly.
For each RSSN iteration, we record whether the accepted step is a Newton step or a safeguard step.
The safeguard steps are concentrated in the early iterations. 
After this initial phase, the method switches almost entirely to Newton steps, and the DRS residual decreases rapidly.
This behavior is consistent with the theoretical role of the safeguards: they stabilize the early global phase, while the regularized semismooth Newton step dominates in the local regime.

%% file: appendix/Experiment/additional_experiments.tex
\subsection{Additional multivariate square-root Lasso simulation results}
\label{app:additional_nuclear_simulation}

This appendix reports additional %
simulation results for nuclear norm loss with
two covariance models not shown in the main text.
The main text focuses on the varying-condition-number covariance model.
Here we consider the compound-symmetry and latent-factor covariance models to check whether the empirical behavior of RSSN is robust to different forms of cross-response dependence.

For completeness, we first note the covariance model used in the main text.

\paragraph{Varying-condition-number model.}
The covariance matrix is given by
\[
  \Sigma_\ast
  =
  2O\Gamma O^\top,
  \qquad
  \Gamma=\operatorname{diag}(\gamma_1,\dots,\gamma_q),
\]
where $O\in\mathbb R^{q\times q}$ is a randomly generated orthogonal matrix.
The diagonal entries $\gamma_i$ are equally spaced from $1$ to $1/\kappa$, so that $\kappa$ controls the condition number of $\Sigma_\ast$.
This model is used in the main text and tests the effect of increasingly ill-conditioned cross-response covariance.

\paragraph{Compound-symmetry model.}
The covariance matrix is given by
\[
  \Sigma_\ast
  =
  3\{(1-\xi)I_q+\xi \mathbf 1_q\mathbf 1_q^\top\},
\]
where $\xi\in[0,1)$ controls the strength of cross-response dependence.
Larger values of $\xi$ induce stronger positive correlations among the response dimensions.

\paragraph{Latent-factor model.}
The covariance matrix is given by
\[
  \Sigma_\ast
  =
  R^\top R+0.05I_q,
\]
where $R$ is a low-rank factor loading matrix.
This model induces cross-response dependence through a small number of latent factors, together with additional isotropic noise.

\begin{figure}[ht]
\centering
\includegraphics[width=0.92\textwidth]{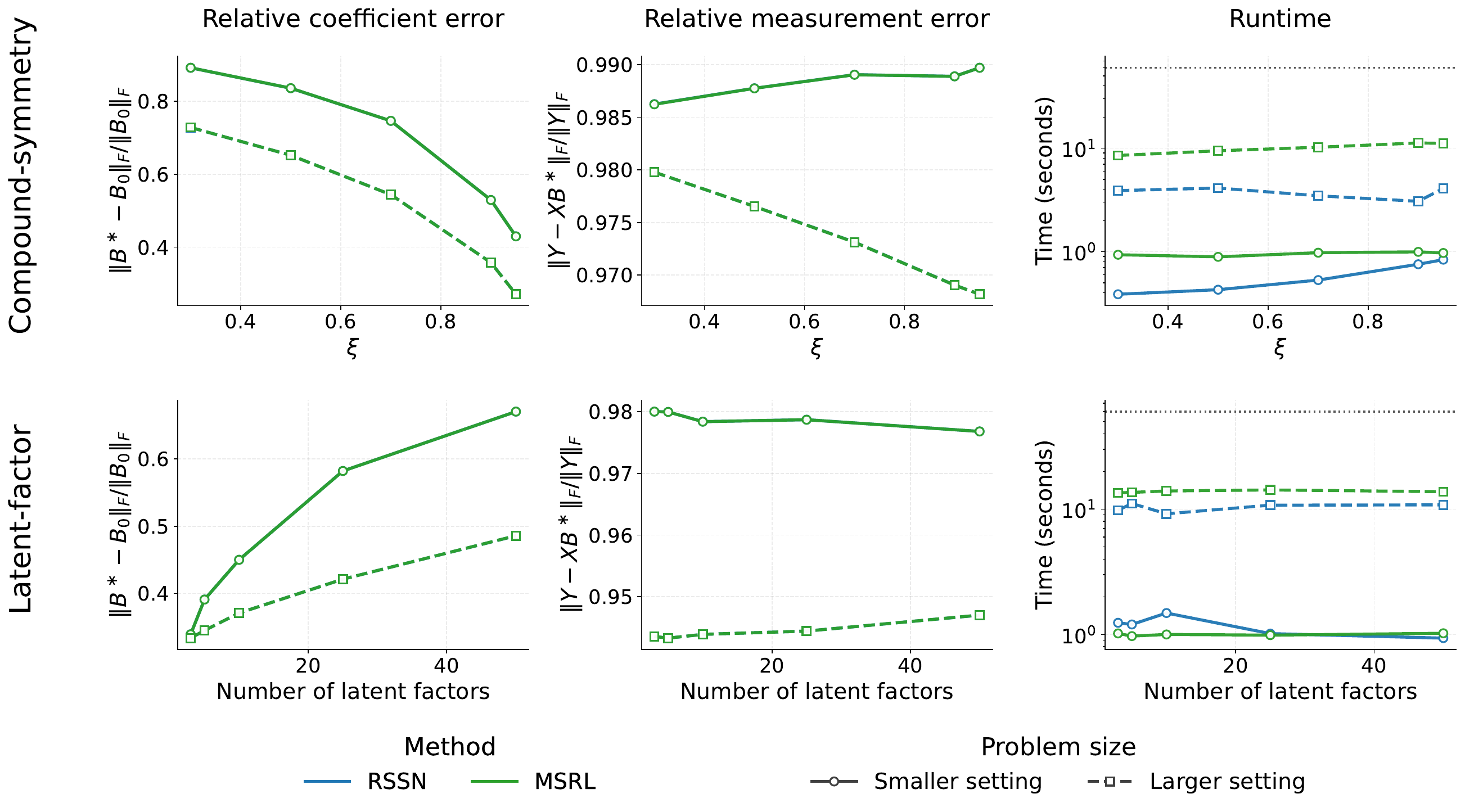}
\caption{
Final-solution metrics for the nuclear simulation under the compound-symmetry and latent-factor covariance models.
}
\label{fig:app_nuclear_summary}
\end{figure}

Figure~\ref{fig:app_nuclear_summary} reports final-solution metrics for two problem sizes:
\[
  (n,p,q,s)=(200,500,50,5),\quad
  (800,2000,200,20).
\]
The results are consistent with the varying-condition-number model reported in the main text.
Across both covariance models, RSSN and MSRL attain nearly identical statistical metrics when evaluated at the same reference objective level.
Thus, changing the covariance structure does not change the statistical target reached by the two methods.

The main difference remains computational.
RSSN reaches the target objective level faster across the reported settings, with a clearer advantage in larger problem instances.
The size of the speedup varies across covariance models, but RSSN remains stable across problem sizes and covariance parameters.
These results support the interpretation in the main text that RSSN preserves the statistical solution reached by the baseline while reducing the computational cost of high-accuracy optimization.

\begin{figure}[ht]
\centering
\includegraphics[width=0.92\textwidth]{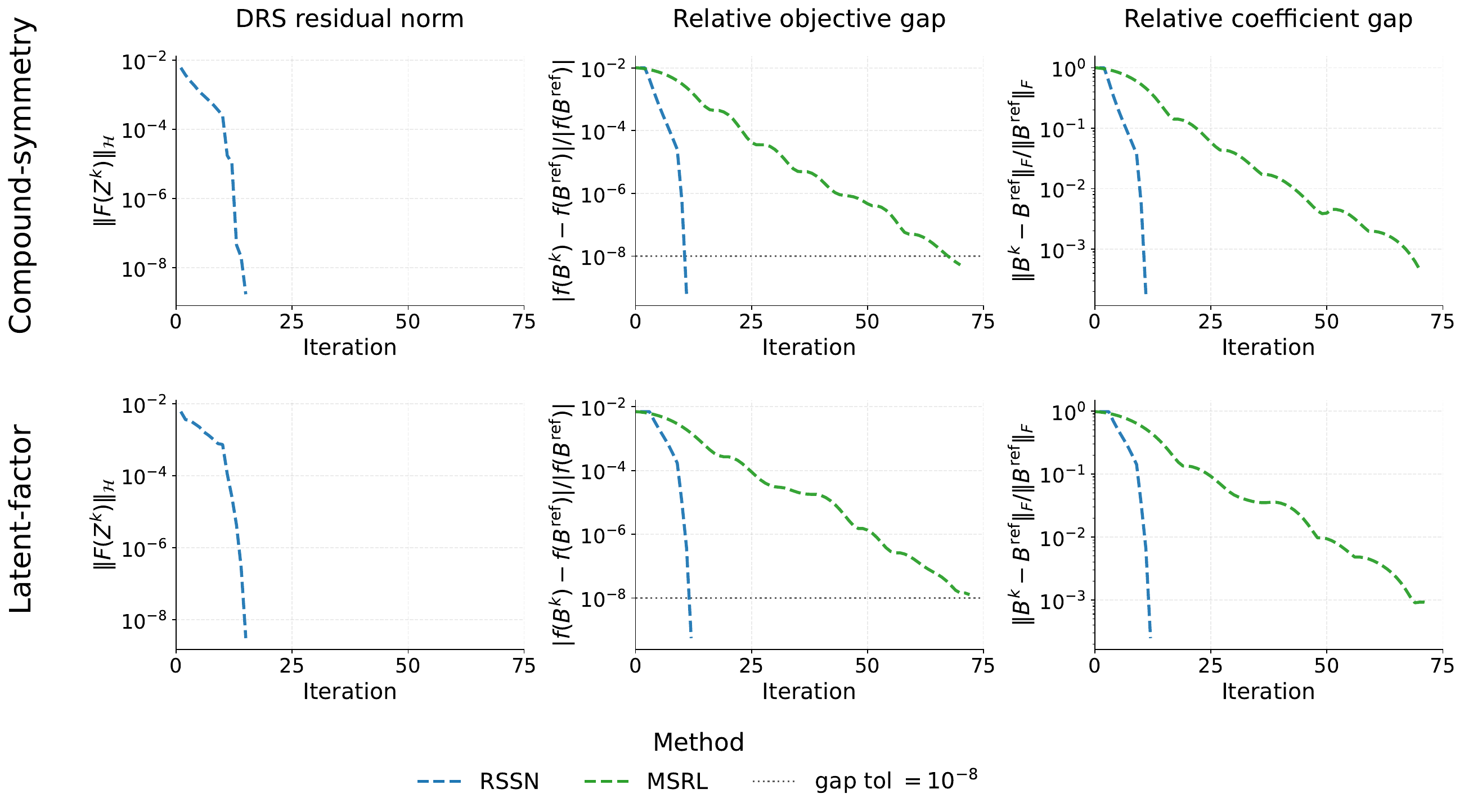}
\caption{
Representative iteration traces for the nuclear simulation under the compound-symmetry and latent-factor covariance models.
}
\label{fig:app_nuclear_trace}
\end{figure}

Figure~\ref{fig:app_nuclear_trace} shows representative iteration traces for the largest setting $(n,p,q,s)=(800,2000,200,20)$.
In both covariance models, RSSN reaches the reference objective level in far fewer iterations than MSRL.
The RSSN residual and objective gap decrease rapidly, while MSRL approaches the same reference solution more gradually.
Thus, the same computational mechanism observed in the main text persists under the additional covariance models.

\subsection{Optimization traces for the LIHC data}
\label{app:real_data_traces}

\begin{figure}[ht]
\centering
\includegraphics[width=0.92\textwidth]{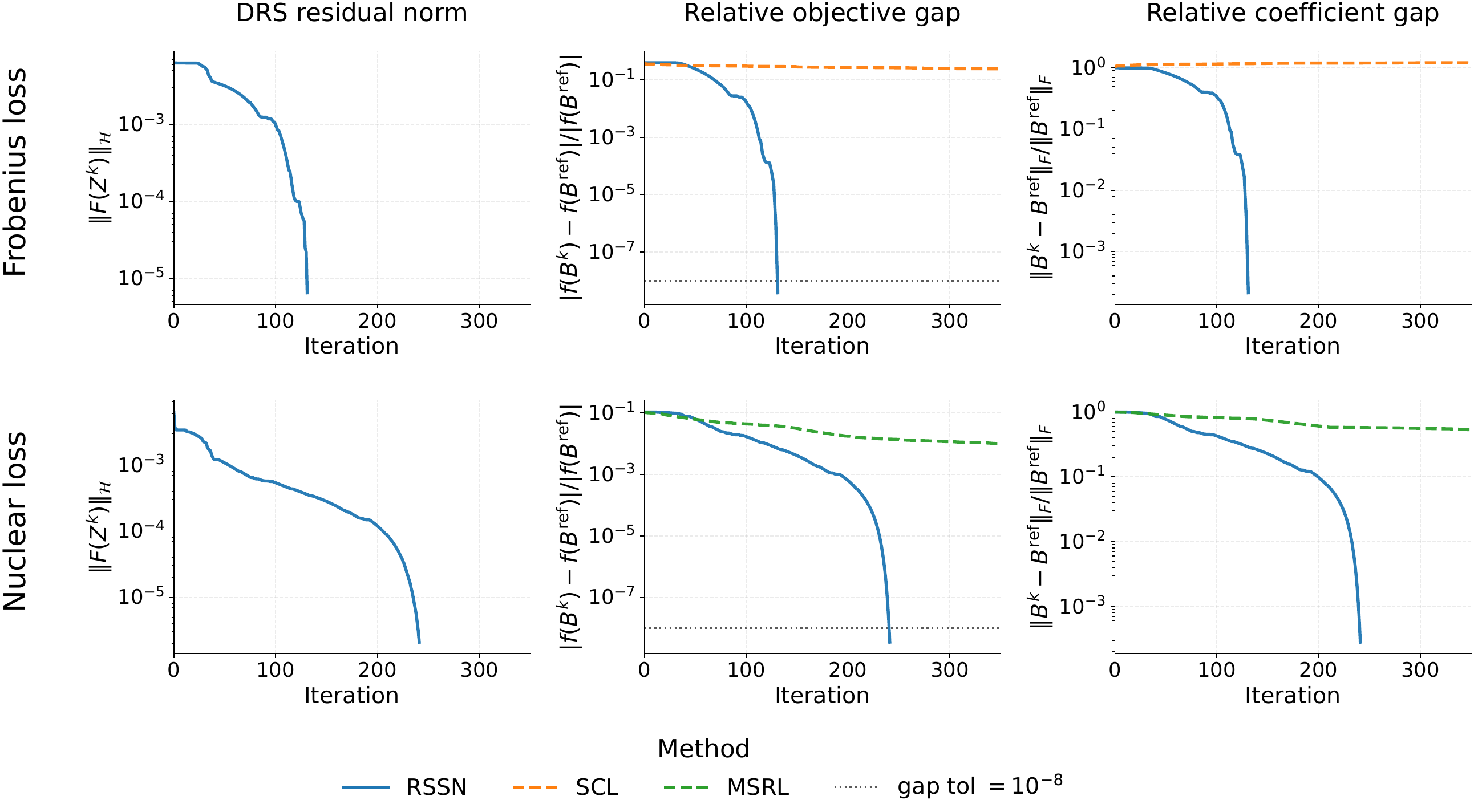}
\caption{
Representative iteration traces on the LIHC dataset with $(p,q)=(10{,}000,100)$.
}
\label{fig:real_trace}
\end{figure}

To complement the aggregate runtime results in Table~\ref{tab:real_data_summary}, we report representative iteration traces for the LIHC experiment.
Figure~\ref{fig:real_trace} shows representative optimization traces on the LIHC data with $(p,q)=(10{,}000,100)$.
For both losses, RSSN reaches the reference objective level in substantially fewer iterations than the corresponding baseline.
The baselines progress more gradually, with SCL stagnating in the Frobenius case and MSRL remaining above the target tolerance in the nuclear case.
These traces are consistent with the fast local behavior of the semismooth Newton step and help explain the runtime gains reported in Table~\ref{tab:real_data_summary}.

\subsection{Full real-data metrics}
\label{app:full_real_metrics}

Table~\ref{tab:app_real_full_metrics} reports the
test prediction and training objective metrics
of the final solutions, complementing the convergence
counts and median times to tolerance in
Table~\ref{tab:real_data_summary}.
RSSN and the corresponding baseline are evaluated
using the same selected tuning parameter.

\begin{table}[ht]
\centering
\caption{
Full real-data prediction and objective metrics
averaged over 30 replications.
The averages include runs that did not reach the target tolerance within the 300-second time limit.
Entries are reported as ``RSSN / baseline'', where the
baseline is SCL for the Frobenius norm loss and MSRL
for the nuclear norm loss.
The column PE denotes FPE for the Frobenius norm loss
and NPE for the nuclear norm loss.
OOM indicates that MSRL ran out of memory.
}
\vspace{0.3em}
\label{tab:app_real_full_metrics}
\small
\setlength{\tabcolsep}{6pt}
\begin{tabular}{rrccc}
\toprule
$p$ & $q$ & WPE & PE & Objective \\
\midrule
\multicolumn{5}{l}{\textit{Frobenius norm loss: RSSN / SCL}} \\
\midrule
1000 & 50
& 0.637 / 0.637
& 0.182 / 0.182
& 2.308 / 2.308 \\

1000 & 100
& 0.579 / 0.579
& 0.222 / 0.222
& 2.179 / 2.179 \\

1000 & 200
& 0.631 / 0.631
& 0.294 / 0.294
& 1.912 / 1.912 \\

10000 & 50
& 0.500 / 0.500
& 0.160 / 0.160
& 2.033 / 2.034 \\

10000 & 100
& 0.516 / 0.516
& 0.209 / 0.209
& 1.924 / 1.924 \\

10000 & 200
& 0.522 / 0.522
& 0.265 / 0.265
& 1.714 / 1.715 \\

100000 & 50
& 0.482 / 0.516
& 0.158 / 0.163
& 1.906 / 2.088 \\

100000 & 100
& 0.497 / 0.541
& 0.205 / 0.215
& 1.849 / 1.980 \\

100000 & 200
& 0.515 / 0.564
& 0.264 / 0.278
& 1.637 / 1.809 \\

\midrule
\multicolumn{5}{l}{\textit{Nuclear norm loss: RSSN / MSRL}} \\
\midrule
1000 & 50
& 0.656 / 0.656
& 1.094 / 1.094
& 2.049 / 2.049 \\

1000 & 100
& 0.623 / 0.623
& 1.752 / 1.752
& 1.823 / 1.823 \\

1000 & 200
& 0.752 / 0.752
& 2.687 / 2.687
& 1.539 / 1.539 \\

10000 & 50
& 0.522 / 0.522
& 1.001 / 1.001
& 1.971 / 1.971 \\

10000 & 100
& 0.600 / 0.600
& 1.730 / 1.730
& 1.783 / 1.783 \\

10000 & 200
& 0.779 / 0.779
& 2.720 / 2.720
& 1.550 / 1.550 \\

100000 & 50
& 0.507 / OOM
& 0.982 / OOM
& 2.010 / OOM \\

100000 & 100
& 0.609 / OOM
& 1.752 / OOM
& 1.825 / OOM \\

100000 & 200
& 0.741 / OOM
& 2.648 / OOM
& 1.558 / OOM \\
\bottomrule

\end{tabular}
\end{table}

For the Frobenius norm loss, RSSN and SCL achieve
nearly identical WPE, FPE, and training objective
values for $p=1{,}000$ and $p=10{,}000$.
However, while both methods reach the target tolerance
in all replications with $p=1{,}000$, SCL fails to do so
in all replications with $p=10{,}000$.
Thus, similar final prediction and objective metrics
do not necessarily imply that the target optimization
accuracy is reached.
For $p=100{,}000$, SCL yields larger prediction errors
and objective values than RSSN across all settings.

For the nuclear norm loss, RSSN and MSRL achieve
essentially identical WPE, NPE, and training objective
values after rounding in all non-OOM settings.
Nevertheless, Table~\ref{tab:real_data_summary} shows
that MSRL reaches the target tolerance less reliably
as the problem size increases.
In particular, for $(p,q)=(10{,}000,200)$, none of the
MSRL runs reaches the target tolerance within 300 seconds,
despite the similar final metrics.
For $p=100{,}000$, MSRL runs out of memory in all settings,
so no corresponding prediction or objective metrics
are available.

Overall, these results show that comparable final
prediction performance does not necessarily imply
comparable optimization accuracy.
RSSN more reliably reaches the target tolerance
and scales better than the corresponding baselines,
particularly in the large-$p$ settings.